\documentclass[12pt]{article}
\usepackage{amsmath,amssymb,amsthm}

\usepackage[english]{babel}
\usepackage[latin1]{inputenc}
\usepackage[T1]{fontenc}
\usepackage{graphicx,color}
\usepackage{xcolor}
\usepackage[hidelinks,bookmarks=false]{hyperref}
\usepackage{pdfsync}

\newtheorem{theorem}{Theorem}
\newtheorem{definition}{Definition}
\newtheorem{lemma}{Lemma}
\newtheorem{corollary}{Corollary}
\newtheorem{proposition}{Proposition}

\numberwithin{equation}{section}

\usepackage[a4paper,left=23mm,right=23mm,top=24mm,bottom=24mm,footskip=12mm]{geometry}
\usepackage{lmodern}
\usepackage[final]{microtype}
\usepackage{etoolbox}
\usepackage{pdfsync}

\allowdisplaybreaks[1]
\makeatletter
\patchcmd{\l@section}{\addvspace{1.0em \@plus\p@}}{\addvspace{0.45em \@plus\p@}}{}{}
\patchcmd{\l@section}{\setlength\@tempdima{1.5em}}{\setlength\@tempdima{1.8em}}{}{}
\renewcommand\section{\@startsection{section}{1}{\z@}  {-2.7ex \@plus -0.8ex \@minus -0.2ex}  {1.25ex \@plus 0.3ex}  {\normalfont\Large\bfseries\raggedright}}
\renewcommand\subsection{\@startsection{subsection}{2}{\z@}  {-2.2ex \@plus -0.6ex \@minus -0.2ex}  {0.9ex \@plus 0.2ex}  {\normalfont\large\bfseries\raggedright}}
\renewcommand\subsubsection{\@startsection{subsubsection}{3}{\z@}  {-1.8ex \@plus -0.5ex \@minus -0.2ex}  {0.7ex \@plus 0.2ex}  {\normalfont\normalsize\bfseries\raggedright}}
\makeatother
\AtBeginDocument{  \setlength{\abovedisplayskip}{8pt plus 2pt minus 2pt}  \setlength{\belowdisplayskip}{8pt plus 2pt minus 2pt}  \setlength{\abovedisplayshortskip}{5pt plus 2pt minus 1pt}  \setlength{\belowdisplayshortskip}{5pt plus 2pt minus 1pt}}
\newcommand{\ACproofstart}{\par\addvspace{5pt plus 1pt}\noindent}

\begin{document}

{\centering\LARGE\bfseries A deterministic, polynomial factorization algorithm\par}
\vspace{7pt}

\centerline{\large\textbf{L.~Accardi and F.~Cappellini}}
\vspace{3pt}
\centerline{\small{Centro Vito Volterra , University of Roma Tor Vergata}}
\centerline{\small{Via Columbia 2, 00133 Roma, Italy}}
\centerline{\small{accardi@volterra.uniroma2.it,  cappellinifrancesco@virgilio.it}}

\bigskip

{\centering
\textbf{Abstract}\par

We describe an algorithm that realizes what stated in the title.\\
The algorithm produces all the factorizations of a given input integer simultaneously.\par
}

{\normalcolor\small\setlength{\parskip}{0pt}\linespread{1}\selectfont\tableofcontents}

\section{Introduction}\label{sec:Introduction}

\noindent Our starting point is a number $n\in\mathbb{N}^*$ with $n\geq 2$ and our goal is
to construct a deterministic, polynomial algorithm to determine if $n$ is prime and, if not,
to determine {\color{black} simultaneously, i.e. without restarting the algorithm from the reduced number,} all its non-trivial factorizations.\\

{\color{black}
\noindent
 We have consulted several books on number theory, in particular
{\color{blue}[\href{https://link.springer.com/book/10.1007/978-1-4757-5579-4}{6},
\href{https://www.cambridge.org/core/books/the-higher-arithmetic/DDEFF69B28C5E3D66C228102D920F566}{7},
\href{https://link.springer.com/book/10.1007/978-1-4939-7560-0}{8},
\href{https://academic.oup.com/book/54489}{9},
\href{https://link.springer.com/book/10.1007/978-1-4757-2103-4}{10},
\href{https://www.wiley-vch.de/en/areas-interest/mathematics-statistics/mathematics-16ma/number-theory-16mac/an-introduction-to-the-theory-of-numbers-978-0-471-62546-9}{11}]},\\
but for the references to the standard terminology and the basic results in number
theory, we refer to {\color{blue}\href{https://academic.oup.com/book/54489}{\NoHyper\cite{HardyWright2008}\endNoHyper}} which covers the theoretical aspects relevant to the present work in a clear and concise manner.
}\\

\noindent An algorithm is said to be \textbf{polynomial} in $n$ if:\\
(i) it stops after a number of steps bounded by a polynomial function in $\log(n)$ (i.e. the bit-length of $n$);\\
(ii)  each step involves only operations which can be executed in polynomial time.

\noindent The above definition is widely used in information theory and gives a good intuitive
representation of the notion of \textbf{algorithm polynomial in $n$}.\\ A rigorous mathematical
definition of this notion is the object of complexity theory and will not be discussed in this paper.

\section{Notations}\label{sec:Notations}

We denote by $\mathbb{N}$ the set of natural integers including zero and by
$$
\mathbb{N}^* := \mathbb{N}\setminus \{0\}
$$
and we use similar notation for other rings or fields
$$
\mathbb{R}^*:=\mathbb{R}\setminus\{0\} \quad;\quad \mathbb{C}^*:=\mathbb{C}\setminus\{0\}
\mathbb{Z}^*:=\mathbb{Z}\setminus\{0\} \quad;\quad  \mathbb{Z}^*_{q}:=\mathbb{Z}^*_{q}\setminus\{0\}
\quad;\quad \dots
$$
In the following $n$ will be fixed and we will introduce several sets, numbers and functions
which depend on $n$.
To simplify the notations, when no confusion can arise, we will omit the explicit dependence
on $n$ of these sets, numbers and functions.\\
\noindent The notations introduced below will be systematically used in the following.\\
If $G$ is a multiplicative semigroup (in particular, the multiplicative semigroup
underlying a ring or a field),
\begin{equation}\label{df-Sqr(G)}
\hbox{Sqr}(G)
:=\{\hbox{ squares in } G \}
:=\{x\in G \colon \exists b\in G\hbox{ such that } x=b^2 \}
\end{equation}
If $I\subseteq \mathbb{N}$,
\begin{equation}\label{df-Sqr(I)}
\hbox{Sqr}(I)
:= I\cap \hbox{Sqr}(\mathbb{N})
\end{equation}

If $a,b\in\mathbb{R}_{+}:= [0,+\infty)$, we will use the notation
\begin{equation}\label{df-interv-in-N}
[a,b] := \{m\in\mathbb{N} \colon a \le m \le b\}
= [\lceil a\rceil,\lfloor b\rfloor]
\end{equation}
with the convention that $[a,b]=\emptyset$ if $\lceil a\rceil>\lfloor b\rfloor$.
{\color{black}
In other words, unless otherwise specified, all intervals in this paper are integer intervals.
}
In particular, for $m,n\in \mathbb{N}$, one has
\begin{equation}\label{notat-[m,n]}
m\le n:\quad x\in [m,n] \iff x\in \{m,m+1,\dots, n\} \quad;\quad m>n \Rightarrow [m,n] := \emptyset
\end{equation}
Given two functions $f, g \colon \mathbb{N} \to \mathbb{R}_{+}$, {\color{black} we} denote
\begin{equation}\label{df-symb-f-sym-g}
f\sim g \iff
\end{equation}
$$
\iff \exists 0< c_{1}<c_{2}\in\mathbb{R} \colon c_{1}g(m)\le f(m)\le c_{2} g(m)
 \ \hbox{ as } m\to +\infty
$$
Note that, since \eqref{df-symb-f-sym-g} is equivalent to $(1/c_{2})f(m)\le g(m)\le (1/c_{1})f(m)$,
the relation $f\sim g$ is an equivalence relation.
Often, we explicitly display the independent variable and we write $f(m)\sim g(m)$.
We use $A \iff B$ to denote logical equivalence, whereas
$$
A\equiv B\pmod q  \iff q \, | \, (A-B) \quad,\quad A, B\in\mathbb{N}
$$

\section{Composite numbers, prime numbers and isolated semi--groups}

\begin{definition}\label{df:n-composite}\upshape
{\color{black}
By an ordered pair--\textbf{factorization}
}
of a natural integer $n\in\mathbb{N}^*$
we mean an ordered pair $(u,v)\in\mathbb{N}^*\times\mathbb{N}^*$ satisfying
\begin{equation}\label{uv-ord-fact}
u \ge v > 1
\end{equation}
\begin{equation}\label{n=uv}
n = u v \ \hbox{ with } \ u,v\in\mathbb{N}^*
\end{equation}
If $S\subseteq\mathbb{N}^*$ and $(u,v)\in S\times S$, we say that the factorization is
\textbf{in $S$}.\\
{\color{black}
In the following we will simply say \textbf{factorization} because in this paper no other
type of factorizations in $\mathbb{N}^*$ will be considered. In other words, we use the word
factorization as synonymous of \textit{non-trivial factorization}.
}
The ordered pair $(n,1)$ is called the \textbf{trivial factorization} of $n$. It satisfies
\eqref{n=uv} for every $n\in\mathbb{N}^*\setminus\{1\}$.
$n$ is called \textbf{prime} if it admits only the trivial factorization.
Otherwise, it is called \textbf{composite}.
{\color{blue}\href{https://academic.oup.com/book/54489}{\NoHyper\cite[pp.~1--3]{HardyWright2008}\endNoHyper}}.
\end{definition}
\begin{definition}\label{df-isol-sgr}\upshape
Let $S$ be a multiplicative semi--group (i.e. with composition law noted multiplicatively)
with identity $1$.
A sub--semi--group $S'\subseteq S$ is called \textbf{isolated} if $1\notin S'$ and for every
$n\in S'$ and every decomposition $n= xy$ with both $x,y \ne 1$, necessarily $x, y\in S'$.
$S'$ is called \textbf{semi--isolated} if, in the same conditions, one can only say that either
$x\in S'$ or  $y\in S'$.
\end{definition}
\noindent We are interested in the case when $S=\mathbb{N}^*$. In this case  an epitomizing
example of isolated sub--semi--group is given by
\begin{equation}\label{df-S(p1,...,ps)}
\mathbb{S}_{p_{1},\dots,p_{s}} :=
\left\{n\in\mathbb{N}^*\setminus\{1\} \colon
\hbox{ $n$ is not divisible by any $p_{j}$, $j\in\{1,\dots,s\}$}\right\}
\end{equation}
where $s\in\mathbb{N}^*$ and $\{p_{1}<p_{2}<\dots < p_{s}\}$ is an increasing sequence of
primes.\\ In this paper we will only consider
{\color{black}
\begin{equation}\label{df-S}
\mathbb{S}_{2,3} :=
\left\{n\in\mathbb{N}^*\setminus\{1\} \colon \hbox{ $n$ is not divisible by either $2$ or $3$}\right\}
\end{equation}
}
\begin{proposition}\label{thm-S-isol-sgr}\upshape
$5$ is the smallest element of $\mathbb{S}_{2,3}$, $25$ the smallest composite element
and $\mathbb{S}_{2,3}$ is an isolated multiplicative sub--semi--group of $\mathbb{N}$.
\end{proposition}
\ACproofstart \textbf{Proof}.
\noindent The first statement follows because $5$ is the smallest natural integer $>3$ and not
divisible by either $2$ or $3$. The second one follow by inspection of the numbers between $6$
and $24$.
Clearly the product of two numbers not divisible by either $2$ or $3$ has the same property.
So, $\mathbb{S}_{2,3}$ is a semi-group. It is isolated because, if $\mathbb{S}_{2,3}\ni n = xy$
is a non-trivial decomposition of $n$, then $x,y\in \mathbb{N}^*\setminus\{1\}$ cannot contain multiples of $2$ or $3$, so they must be in $\mathbb{S}_{2,3}$.
\qquad$\square$
\begin{proposition}\label{cor:capp.df-f}\upshape
(i) We introduce the function
\begin{equation}\label{capp-df-f}
f\colon x\in
{\color{black}
\mathbb{N}^*\setminus\{1\}
}
\rightarrow
\begin{cases}
3x-1, & \mbox{if $x$ is even }  \\
3x-2, & \mbox{if $x$ is odd}
\end{cases}
\end{equation}
and, for every $A\subseteq\mathbb{N}$, we interpret $f(A)$ as a shorthand notation for $f\!\left(A\cap(\mathbb{N}^*\setminus\{1\})\right)$.
With these notations, $f$ satisfies the following identities:
\begin{equation}\label{f(2N+0,1)=(6N-pm-1)}
f(2\mathbb{N}) = 6\mathbb{N}^*-1   \quad;\quad
f(2\mathbb{N}+1) =  6\mathbb{N}^*+1
\end{equation}
\begin{equation}\label{f(2N)-f(2N+1)-part-f(N)}
f(\mathbb{N})= \left(6\mathbb{N}^*-1\right) \cup  \left(6\mathbb{N}^*+1\right)  \qquad;\qquad
\left(6\mathbb{N}^*-1\right) \cap  \left(6\mathbb{N}^*+1\right) = \emptyset
\end{equation}
\begin{equation}\label{S=Range(f)}
\mathbb{S}_{2,3}
=f(\mathbb{N})=\hbox{Range}(f)
=\{n\in\mathbb{N}\colon\exists x\in\mathbb{N}^*\setminus\{1\}, \ f(x)=n\}
\end{equation}
In particular
\begin{equation}\label{S=(6N-1)-cup-(6N+1)}
 \mathbb{S}_{2,3} = f(\mathbb{N})
\overset{\eqref{f(2N+0,1)=(6N-pm-1)}}{=}
\left(6\mathbb{N}^*+1\right) \cup \left(6\mathbb{N}^*-1\right)
\end{equation}
and the union is disjoint. \\
(ii) $f$ is strictly increasing and

(iii) the left inverse of $f$: $f^{-1}:f(\mathbb{N})\to  \mathbb{N}$ is given by
\begin{equation}\label{f-1(m)=[m/3]+1}
f^{-1}(n) =\begin{cases}
            \frac{n+2}{3}, & \mbox{if } n \in f(2\mathbb{N}+1)  \\
             \frac{n+1}{3}, & \mbox{if } n \in f(2\mathbb{N})
           \end{cases}
\qquad,\qquad\forall n\in  f(\mathbb{N})
\end{equation}
\end{proposition}
\ACproofstart \textbf{Proof}.
(i) Both $2\mathbb{N}^*$ and $(2\mathbb{N}^*+1)\setminus\{1\}$ are in the domain
\eqref{capp-df-f} of $f$. For $2k\in\mathbb{N}^*\setminus\{1\}$, one has
$$
f(2k)=3(2k)-1=6k-1
$$
hence
$$
f(2\mathbb{N}^*)=\{6k-1:\ k\in\mathbb{N}^*\}=6\mathbb{N}^*-1
$$
Similarly, for $2k+1\in\mathbb{N}\setminus\{0,1\}$, one has
$$
f(2k+1)=3(2k+1)-2=6k+1
$$
so
$$
f(2\mathbb{N}+1)=\{6k+1:\ k\in\mathbb{N}^*\}=6\mathbb{N}^*+1
$$
This proves \eqref{f(2N+0,1)=(6N-pm-1)}. \eqref{f(2N)-f(2N+1)-part-f(N)} follows from the fact that
a number cannot be congruent modulo $6$ to both $1$ and $-1$. Since
\begin{equation}\label{Range-f-1}
f(\mathbb{N})
=f(2\mathbb{N})\cup f(2\mathbb{N}+1)
=\left(6\mathbb{N}^*-1\right) \cup \left(6\mathbb{N}^*+1\right)
=\left(2\mathbb{N}^*+1\right)\setminus 3\mathbb{N}^*
\end{equation}
elements in the range of $f$ are not divisible by $2$ and, by inspection of
\eqref{Range-f-1}, we see that
they are not divisible by $3$. So, $f(\mathbb{N})\subseteq \mathbb{S}_{2,3}$.
Conversely, an element $n\in \mathbb{S}_{2,3}$ is divisible by neither $2$ nor $3$, hence
it has the form $n = r + 6k$ with $r\in\{1,\dots,5\}$. Since the definition of $\mathbb{S}_{2,3}$
excludes the cases $r\in\{2,3,4\}$, the only remaining possibilities are $r=+1$ or $r=5$ which,
modulo $6$, is equivalent to $r=-1$. So, $n\in\left(6\mathbb{N}^*-1\right) \cup
\left(6\mathbb{N}^*+1\right)\overset{\eqref{Range-f-1}}{=}f(\mathbb{N})$, or equivalently
$\mathbb{S}_{2,3}\subseteq f(\mathbb{N}) $.
This proves (i).

\noindent (ii) $f$ is strictly increasing.
If $x$ and $y$ are both even or both odd, the statement is clear because both functions
$x\mapsto 3x-1$ and $x\mapsto 3x-2$ are strictly increasing.
If $x>y$, then:\\
-- if $x$ is even and $y$ is odd
$$
f(x) = 3x-1 > 3y-2 \iff 3x > 3y-1  \iff 3(x-y) > -1
$$
If $x$ is odd and $y$ is even
$$
f(x) = 3x-2 > 3y-1 \iff 3x > 3y+1  \iff 3(x-y) > 1
$$
which is identically satisfied. This proves (ii).

\noindent (iii)
Recall that, for $x\in\mathbb{N}^*\setminus\{1\}$,
$$
f(x)=
\begin{cases}
3x-1, & \hbox{if $x$ is even}\\
3x-2, & \hbox{if $x$ is odd}
\end{cases}
\iff
\begin{cases}
x = \frac{f(x)+1}{3} \ , & \hbox{ if $x$ is even}\\
x = \frac{f(x)+2}{3} \ , & \hbox{if $x$ is odd}
\end{cases}
$$
and this is equivalent to \eqref{f-1(m)=[m/3]+1}.
$\qquad\square$

\noindent\textbf{Remark}.
For future use, notice that, given $n\in\mathbb{N}^*\setminus\{1\}$, one has
\begin{equation}\label{decide-if-n-in-S-pm}
n \ \in \begin{cases}
\left(6\mathbb{N}^* + 1\right), & \iff 6 \, | \, (n-1) \\
\left(6\mathbb{N}^* - 1\right), & \iff 6 \, | \, (n+1)
        \end{cases}
\end{equation}
So, with at most two divisions by $6$, we can decide if: \\
-- $n \ \in \mathbb{S}_{2,3}$;\\
-- $n \ \in \left(6\mathbb{N}^* + 1\right)$;\\
-- $n \ \in \left(6\mathbb{N}^* - 1\right)$;
\begin{proposition}\label{mult-tab-(6N-pm-1)sum}\upshape
The sets $\left(6\mathbb{N}^*\pm 1\right) \subset f(\mathbb{N})$ satisfy the following
multiplication table:
\begin{equation}\label{(6N+1)(6N+1)sum}
\left(6\mathbb{N}^* + 1\right)\left(6\mathbb{N}^* + 1\right)
\subset 6\mathbb{N}^* + 1
\end{equation}
\begin{equation}\label{(6N-1)(6N-1)sum}
\left(6\mathbb{N}^* - 1\right)\left(6\mathbb{N}^* - 1\right)
\subset 6\mathbb{N}^* + 1
\end{equation}
\begin{equation}\label{(6N-1)(6N+1)sum}
\left(6\mathbb{N}^* + 1\right)\left(6\mathbb{N}^* - 1\right)
=\left(6\mathbb{N}^* - 1\right)\left(6\mathbb{N}^* + 1\right)
\subset 6\mathbb{N}^* - 1
\end{equation}
In particular, $6\mathbb{N}^* + 1$ is a non--semi--isolated  multiplicative semi--group which acts by
multiplication on $6\mathbb{N}^* - 1$, i.e. it maps it into itself.
$6\mathbb{N}^* - 1$ is not a multiplicative semi--group, but the product of any two elements of it
gives an element in $6\mathbb{N}^* + 1$.
\end{proposition}
\ACproofstart \textbf{Proof.}
Let $a,b\in\mathbb{N}^*$ (i.e.\ $a,b\in\mathbb{N}\setminus\{0\}$)
\eqref{(6N+1)(6N+1)sum} follows from the fact that, if $x=6a+1$ and $y=6b+1$, then
$$
xy=(6a+1)(6b+1)=36ab+6a+6b+1=6(6ab+a+b)+1\in 6\mathbb{N}^*+1
$$
So, $6\mathbb{N}^* + 1$ is a semi--group.
If $x=6a-1$ and $y=6b-1$, then
$$
xy=(6a-1)(6b-1)=36ab-6a-6b+1=6(6ab-a-b)+1\in 6\mathbb{N}^*+1
$$
and
$$
6ab-a-b\ge 6\cdot 1\cdot 1-1-1=4\in\mathbb{N}^*
$$
This proves \eqref{(6N-1)(6N-1)sum} which implies that $6\mathbb{N}^* + 1$ is not
a semi--isolated semi--group.
Finally, if $x=6a+1$ and $y=6b-1$, then
$$
xy=(6a+1)(6b-1)=36ab-6a+6b-1=6(6ab-a+b)-1\in 6\mathbb{N}^*-1
$$
and
$$
6ab-a+b\ge 6\cdot 1\cdot 1-1+1=6\in\mathbb{N}^*
$$
By commutativity, also $(6\mathbb{N}^*-1)(6\mathbb{N}^*+1)\subseteq 6\mathbb{N}^*-1$.
This proves \eqref{(6N-1)(6N+1)sum}.
$\square$

\section{Characterization of the composite numbers in $\mathbb{S}_{2,3}$: the partition $\hbox{Comp}(\mathbb{S}_{2,3})=S_{+}\cup S_{-}$}

\begin{theorem}\label{thm:3-clss-comp-numbs}\upshape
(i) Denoting
\begin{equation}\label{notat-Comp(mathbb(S23))}
\hbox{Comp}(\mathbb{S}_{2,3}) := \{ \hbox{Composite numbers in }\mathbb{S}_{2,3} \}
\end{equation}
A number $n\in \hbox{Comp}(\mathbb{S}_{2,3})$
if and only if it belongs to one of the
following $3$ sets: \\
\begin{equation}\label{df-set-(++)}
\{++\} \, := \left(6\mathbb{N}^* + 1\right)\left(6\mathbb{N}^* + 1\right)
\end{equation}
\begin{equation}\label{df-set-(--)}
\{--\} \, := \left(6\mathbb{N}^* - 1\right)\left(6\mathbb{N}^* - 1\right)
\end{equation}
\begin{equation}\label{df-sets-(+-)=(-+)}
\{+-\} := \left(6\mathbb{N}^* + 1\right)\left(6\mathbb{N}^* - 1\right) =
\left(6\mathbb{N}^* - 1\right)\left(6\mathbb{N}^* + 1\right) =: \{-+\}
\end{equation}
(ii) Denoting
\begin{equation}\label{df-classes-S+S-}
\begin{cases}
S_{+} := \big(\{++\}\cup \{--\}\big) \subset \left(6\mathbb{N}^* + 1\right) \\
S_{-} := \{+-\} = \{-+\} \subset \left(6\mathbb{N}^* - 1\right)
\end{cases}
\end{equation}
we have that
\begin{equation}\label{n-in-S+|iff|n=1(mod6)}
n\in S_{+} \Rightarrow n\equiv 1\pmod 6
\end{equation}
\begin{equation}\label{n-in-S-|iff|n=-1(mod6)}
n\in S_{-} \Rightarrow n\equiv -1\pmod 6
\end{equation}
\begin{equation}\label{Comp(mathbb(S23))=S+cupS-}
\hbox{Comp}(\mathbb{S}_{2,3}) = S_{+}\cup S_{-} = \big(\{++\}\cup \{--\}\big) \, \cup \, \{+-\}
\end{equation}
and the right hand side of \eqref{Comp(mathbb(S23))=S+cupS-} is a partition of
$\hbox{Comp}(\mathbb{S}_{2,3})$, i.e.
\begin{equation}\label{((++)cup(--))cap(+-)=0}
(\{++\}\cup \{--\}) \cap \{+-\} = \emptyset
\end{equation}
(iii)
\begin{equation}\label{(++)cap(--)-ne-0}
\{++\} \cap \{--\} \ne \emptyset
\end{equation}
and any element in $\{++\} \cap \{--\} $ is a product of at least three prime factors, counted with multiplicity.
\end{theorem}
\ACproofstart \textbf{Proof}.
(i). It is clear that any number in $\{++\}\cup \{--\} \cup \{+-\}$ is in the multiplicative
semigroup $\mathbb{S}_{2,3}\overset{\eqref{S=(6N-1)-cup-(6N+1)}}{=}
\left(6\mathbb{N}^*-1\right) \cup \left(6\mathbb{N}^*+1\right)$ and is composite because
neither $\left(6\mathbb{N}^* + 1\right)$ nor $\left(6\mathbb{N}^* - 1\right)$ contain $1$.\\
Conversely, if a number $n\in \mathbb{S}_{2,3}$ is composite then it is the product of two
numbers, say $n=hc$ with both $h$ and $c$ $\ne 1$.
Since $\mathbb{S}_{2,3}$ is an isolated multiplicative semigroup, these two numbers must be in
$\mathbb{S}_{2,3}=\left(6\mathbb{N}^*-1\right) \cup \left(6\mathbb{N}^*+1\right)$ and from
\eqref{f(2N)-f(2N+1)-part-f(N)} we know that the union is disjoint.
So, both $h$ and $c$ must belong to one of the two subsets
$\left(6\mathbb{N}^*-1\right)$ or $\left(6\mathbb{N}^*+1\right)$. This gives a total of $4$ possibilities.
But the commutativity of integer multiplication reduces the number of possibilities to $3$
because $\left(6\mathbb{N}^*-1\right)\, \cdot \, \left(6\mathbb{N}^*+1\right)
=\left(6\mathbb{N}^*+1\right)\, \cdot \, \left(6\mathbb{N}^*-1\right)$
{\color{black}
(point-wise)
}. This proves (i).\\
(ii)  { The inclusions $\subseteq$ in \eqref{df-classes-S+S-} are clear.
That these inclusions are proper follows from the fact that both classes
$\left(6\mathbb{N}^* + 1\right)$ and {$\left(6\mathbb{N}^* - 1\right)$} contain primes.\\
Since the identity \eqref{Comp(mathbb(S23))=S+cupS-} has been proved in (i), we have only to
prove \eqref{((++)cup(--))cap(+-)=0}. This follows from
$$
(\{++\}\cup \{--\}) \cap \{+-\} \overset{\eqref{df-classes-S+S-} }{\subseteq}
\left(6\mathbb{N}^* + 1\right) \cap {\left(6\mathbb{N}^* - 1\right)} = \emptyset
$$
\eqref{(++)cap(--)-ne-0} follows from the fact that, for any mutually different numbers
$h_{1}, h_{2}, h_{3}\in \mathbb{N}^*$, one has
$$
(6h_{1}+1)(6h_{2}-1)(6h_{3}-1)
=\begin{cases}
((6h_{1}+1)(6h_{2}-1)) \, \cdot \, (6h_{3}-1)   \\
(6h_{1}+1) \, \cdot \, ((6h_{2}-1)(6h_{3}-1))
\end{cases}
$$
$$
=\begin{cases}
(36h_{1}h_{2} - 6h_{1} + 6h_{2} -1)(6h_{3}-1)   \\
(6h_{1}+1) (36h_{2}h_{3}-6h_{2}-6h_{3}+1)
\end{cases}
$$
$$
=\begin{cases}
(6(6h_{1}h_{2} - h_{1} + h_{2}) -1)(6h_{3}-1) \in \{--\}  \\
(6h_{1}+1) (6(6h_{2}h_{3}-h_{2}-h_{3})+1)\in \{++\}
\end{cases}
$$
because one easily verifies that both $6h_{1}h_{2} - h_{1} + h_{2}$ and $6h_{2}h_{3}-h_{2}-h_{3}$
are in $\mathbb{N}^*$.
Finally, let $n\in \{++\}\cap \{--\}$. If $n$ had only two prime factors, counted with
multiplicity, say $n=pq$ with primes $p\ge q$, then every
{\color{black}
factorization of $n$ in the sense of Definition \ref{df:n-composite} would be $p\cdot q$.
}
Since $n\in\{++\}$, this would force $p\equiv q\equiv 1\pmod 6$
{\color{black}
and,
}
since $n\in\{--\}$, it would force
$p\equiv q\equiv -1\pmod 6$, a contradiction. Hence every
$n\in\{++\}\cap\{--\}$ has at least three prime factors, counted with multiplicity.
This proves (iii).
$\qquad\square$

\noindent\textbf{Remark}.
For a fixed $n$, the numbers $k_{1}, k_{2}\in\mathbb{N}^*$, and hence the pair $(k,a)$,
need not be uniquely determined within a class, because different non--trivial factorizations
of the same $n$ may produce different representations. Uniqueness holds once a specific
non--trivial factorization is fixed (up to the ordering conventions used below).

\begin{lemma}\label{lm:part-of-(+,-)=(-,+)}\upshape
The sets
\begin{equation}\label{df-(+,-)>=}
\{+,-\}_{\ge} :=  \{n\in\mathbb{S}_{2,3} \colon
n=(6k_{1}+1)(6k_{2}-1) \ , \ \mathbb{N}^*\ni k_{1} \ge k_{2} \}
\end{equation}
$$
\overset{k:= k_{1}}{=}  \{n\in\mathbb{S}_{2,3} \colon
n=(6k+1)(6(k-a)-1) \ , \ k\in\mathbb{N}^* \ , \  a\in \{0,1,\dots, (k-1)\}
$$
\begin{equation}\label{df-(+,-)<}
\{+,-\}_{<} := \{n\in\mathbb{S}_{2,3} \colon
n=(6k_{1}+1)(6k_{2}-1) \ , \ \mathbb{N}^*\ni k_{1} < k_{2} \}
\end{equation}
$$
\overset{ k:= k_{2}}{=}  \{n\in\mathbb{S}_{2,3} \colon
n= (6(k-a)+1)(6k-1) \ , \ k\in\mathbb{N}^* \ , \  a\in \{1,\dots, (k-1)\}\}
$$
are a partition of $\{+,-\} = \{-,+\}$:
\begin{equation}\label{part-of-(+,-)=(-,+)}
\{+,-\} = \{+,-\}_{\ge}\cup \{+,-\}_{<} \quad;\quad
\emptyset = \{+,-\}_{\ge}\cap \{+,-\}_{<}
\end{equation}
\end{lemma}
\ACproofstart \textbf{Proof}.
Consider the set $\{+,-\}_{\ge}$ given by \eqref{df-(+,-)>=}. Then, denoting $k:=k_{1}$,
one has
$$
k_{2} = k-a \hbox{ with } a\in \{0,1,\dots, (k-1)\}
$$
So,
$$
n=(6k_{1}+1)(6k_{2}-1) =(6k+1)(6(k-a)-1)  \hbox{ with } a\in \{0,1,\dots, (k-1)\}
$$
and this proves the second equality in \eqref{df-(+,-)>=}.
{\color{black}
If,
}
in the set $\{+,-\}_{<}$ given by \eqref{df-(+,-)<}, we denote $k:=k_{2}$
{\color{black}
, then
}
$$
k_{1} = k-a \hbox{ with } a\in \{1,\dots, (k-1)\}
$$
So,
$$
n=(6k_{1}+1)(6k_{2}-1) =(6(k-a)+1)(6k-1)  \hbox{ with } {a\in \{1,\dots, (k-1)\}}
$$
and this proves the second equality in \eqref{df-(+,-)<}.\\\\
By construction, the sets $\{+,-\}_{\ge} (= \{+,-\}_{\ge})$ and $\{+,-\}_{<} (= \{+,-\}_{<})$ defined
respectively by \eqref{df-(+,-)>=} and \eqref{df-(+,-)<}, are a partition of $\{+,-\} = \{-,+\}$.
This proves \eqref{part-of-(+,-)=(-,+)}.
$\qquad\square$

\subsection{A different parametrization of $\hbox{Comp}(\mathbb{S}_{2,3})$: the $(k,a)$ pairs   }
\noindent

Due to the crucial role played by the new parametrization in the following, we combine below
in a single statement, the results of Theorem \ref{thm:3-clss-comp-numbs} and Lemma
\ref{lm:part-of-(+,-)=(-,+)}.

\begin{theorem}\label{the-(k,a)-param}\upshape
\noindent\textbf{(New parametrization of $\hbox{Comp}(\mathbb{S}_{2,3})$}.)\\
The following set identities hold:
\begin{equation}\label{case:(6k+1)(6(k-a)+1)}
\{++\}=
\end{equation}
$$
=\Big\{\,n\in\mathbb{S}_{2,3}:\ n=(6k+1)\big(6(k-a)+1\big),\ k\in\mathbb{N}^*,\ a\in\{0,1,\dots,k-1\}\Big\}
$$
\begin{equation}\label{case:(6k-1)(6(k-a)-1)}
\{--\}=
\end{equation}
$$
=\Big\{\,n\in\mathbb{S}_{2,3}:\ n=(6k-1)\big(6(k-a)-1\big),\ k\in\mathbb{N}^*,\ a\in\{0,1,\dots,k-1\}\Big\}
$$
\begin{equation}\label{eq:pm-split}
\{+-\}
=\{+-\}_{\ge}\ \cup\ \{+-\}_{<}
\end{equation}
where
\begin{equation}\label{case:(6k+1)(6(k-a)-1)ge}
\{+-\}_{\ge} =
\end{equation}
$$
=\Big\{\,n\in\mathbb{S}_{2,3}:\ n=(6k+1)\big(6(k-a)-1\big),\ k\in\mathbb{N}^*,\ a\in\{0,1,\dots,k-1\}\Big\}
$$
\begin{equation}\label{case:(6k+1)(6(k-a)-1)<}
\{+-\}_{<}:=
\end{equation}
$$
\Big\{\,n\in\mathbb{S}_{2,3}:\ n=\big(6(k-a)+1\big)(6k-1),\ k\in\mathbb{N}^*,\
 a\in\{1,\dots,k-1\}\Big\}
$$
In particular:\\
(i) the identity \eqref{Comp(mathbb(S23))=S+cupS-} can be refined as follows
\begin{equation}\label{notat-Comp(mathbb(S))-ref}
\hbox{Comp}(\mathbb{S}_{2,3})
= S_{+}\cup S_{-}
= \big(\{++\}\cup \{--\}\big) \, \cup \, \{+-\}_{\ge} \, \cup \,   \{+-\}_{<}
\end{equation}
and all the unions on the right hand side of {\eqref{notat-Comp(mathbb(S))-ref}}, with the exception of
the one in parentheses, are disjoint.\\
(ii) \noindent\textbf{(Compositeness/primality criterion inside $\mathbb{S}_{2,3}$).}\\
A number $n\in\mathbb{S}_{2,3}$ is composite if and only if there exists a pair $(k,a)$
such that $n$ has one of the four forms \eqref{case:(6k+1)(6(k-a)+1)},
\eqref{case:(6k-1)(6(k-a)-1)}, \eqref{case:(6k+1)(6(k-a)-1)ge}, \eqref{case:(6k+1)(6(k-a)-1)<}.
\end{theorem}
\ACproofstart \textbf{Proof}.
From Theorem \ref{thm:3-clss-comp-numbs}, it follows that a number $n\in \mathbb{S}_{2,3}$ is
composite if and only if there exist natural integers $k_{1}, k_{2} \in \mathbb{N}^*$
such that $n$ either has one of the following forms
\begin{equation}\label{--}
n=(6k_{1}-1)\cdot(6k_{2}-1)
\end{equation}
\begin{equation}\label{++}
n=(6k_{1}+1)\cdot(6k_{2}+1)
\end{equation}
\begin{equation}\label{+-}
n=(6k_{1}+1)\cdot(6k_{2}-1)
\end{equation}
where, in \eqref{--} and \eqref{++}, one can always suppose that
\begin{equation}\label{comp-numbs-k1-ge-k2}
k_{1} \ge k_{2}
\end{equation}
\noindent From Theorem \ref{thm:3-clss-comp-numbs} it follows that the $2$ classes
$\{++\}$ and $\{--\}$ can be parametrized respectively by
$$
n=(6k+1)\cdot(6(k-a)+1)=(6k+1)\cdot(6k+1 -6a)
$$
$$
n=(6k-1)\cdot(6(k-a)-1)=(6k-1)\cdot(6k-1 -6a)
$$
where in both cases $k \in\mathbb{N}^*$ and $a\in\{0,1,\dots,k-1\}$.
This proves \eqref{case:(6k+1)(6(k-a)+1)} and \eqref{case:(6k-1)(6(k-a)-1)}.
\eqref{case:(6k+1)(6(k-a)-1)ge} and \eqref{case:(6k+1)(6(k-a)-1)<} follow from Lemma
\ref{lm:part-of-(+,-)=(-,+)}.
\eqref{notat-Comp(mathbb(S))-ref} follows from \eqref{part-of-(+,-)=(-,+)}.
$\square$

\subsubsection{Bijection between (non--trivial) factorizations of $n$ and $(k,a)$ pairs}

\begin{theorem}\label{thm:(k,a)param-3class}\rm
Let
$$
n\in\hbox{Comp}(\mathbb{S}_{2,3})
\overset{\eqref{notat-Comp(mathbb(S))-ref}}{=}
\big(\{++\}\cup \{--\}\big) \, \cup \, \{+-\}_{\ge} \, \cup \,   \{+-\}_{<}
$$
Suppose that
\begin{equation}\label{df-beta-classes}
n\in \beta \in
\bigg\{ \{++\} \, , \, \{--\} \, , \, \{+-\}_{\ge} \, , \, \{+-\}_{<}  \bigg\}
\end{equation}
and let $(k_{\beta},a_{\beta})$ be a parametrization of $n$ within the class $\beta$.\\
Then the pair $(k_{\beta},a_{\beta})$ uniquely defines a factorization of $n$ in $\mathbb{S}_{2,3}$
in the sense of Definition \ref{df:n-composite}, i.e.
\begin{equation}\label{1<v-le-u}
u_{\beta}, v_{\beta}\in\mathbb{S}_{2,3} \ \hbox{ and } \ 1<v_{\beta}\le u_{\beta}
\end{equation}
\begin{equation}\label{u(beta)-v(beta)-factoriz-n}
n=u_{\beta}v_{\beta}
\end{equation}
Explicitly the factorizations \eqref{u(beta)-v(beta)-factoriz-n} have the form:
\begin{equation}\label{case:(6k+1)(6(k-a)+1)b}
n\in\{++\} \ \Rightarrow \ n=(6k+1)\big(6(k-a)+1\big), \
k\in\mathbb{N}^*,\ a\in\{0,1,\dots,k-1\}
\end{equation}
\begin{equation}\label{case:(6k-1)(6(k-a)-1)b}
n\in\{--\} \ \Rightarrow \ n=(6k-1)\big(6(k-a)-1\big)
,\ k\in\mathbb{N}^*,\ a\in\{0,1,\dots,k-1\}
\end{equation}
\begin{equation}\label{case:(6k+1)(6(k-a)-1)ge-b}
n\in\{+-\}_{\ge} \ \Rightarrow \  n=(6k+1)\big(6(k-a)-1\big)
,\ k\in\mathbb{N}^*,\ a\in\{0,1,\dots,k-1\}
\end{equation}
\begin{equation}\label{case:(6k+1)(6(k-a)-1)<b}
n\in\{+-\}_{<} \ \Rightarrow \   n=(6k-1)\big(6(k-a)+1\big)
,\ k\in\mathbb{N}^*,\  a\in\{1,\dots,k-1\}
\end{equation}
Conversely, each factorization $(u,v)$ of $n\in\mathbb{S}_{2,3}$, uniquely and explicitly determines
its class $\beta$, hence the corresponding parametrization $(k_{\beta},a_{\beta})$ of $n$ in
that class. More explicitly, the criteria \eqref{n-in-S+|iff|n=1(mod6)} and
\eqref{n-in-S-|iff|n=-1(mod6)} are refined as follows:
\begin{equation}\label{u=v=1(mod-6)++}
u\equiv v\equiv 1\pmod 6 \ \Rightarrow \ n\in \{++\}
\end{equation}
\begin{equation}\label{u=v=-1(mod-6)--}
u\equiv v\equiv -1\pmod 6 \ \Rightarrow \  n\in \{--\}
\end{equation}
\begin{equation}\label{u=1v=-1(mod-6)+-ge}
u\equiv +1\pmod 6 \hbox{ and }
v\equiv -1\pmod 6 \hbox{ with } u\ge v  \Rightarrow  n\in \{+-\}_{\ge}
\end{equation}
\begin{equation}\label{u=1v=-1(mod-6)+-<}
u\equiv +1\pmod 6 \hbox{ and }
v\equiv -1\pmod 6 \hbox{ with }  u < v  \Rightarrow  n\in \{+-\}_{<}
\end{equation}
\end{theorem}
\ACproofstart \textbf{Proof}.
(i)
Let $n\in \beta $ and $(k_{\beta},a_{\beta})$ be as in the statement. Then, from Theorem
\ref{the-(k,a)-param}, we know that \eqref{case:(6k+1)(6(k-a)+1)b}, \eqref{case:(6k-1)(6(k-a)-1)b},
\eqref{case:(6k+1)(6(k-a)-1)ge-b}, \eqref{case:(6k+1)(6(k-a)-1)<b} hold.
This implies \eqref{u(beta)-v(beta)-factoriz-n}, for any $\beta$ as in \eqref{df-beta-classes}.
So, we have only to prove that the factorization \eqref{u(beta)-v(beta)-factoriz-n} is non--trivial,
i.e. that \eqref{1<v-le-u} holds.
This follows from the fact that, in all the factorizations appearing in
\eqref{case:(6k+1)(6(k-a)+1)b}, $\dots$, \eqref{case:(6k+1)(6(k-a)-1)<b},
the range of the parameter $k$ and the maximum value admissible for $a$ are the same, i.e.
\begin{equation}\label{a-priori-dom-k-a-1}
k\in\mathbb{N}^* \quad ; \quad a\le k-1
\end{equation}
Since the smallest factor appearing in all the above factorizations is
$$
\big(6(k-a)-1\big) \ \overset{\eqref{a-priori-dom-k-a-1}}{\ge} \
\big(6(k-(k-1))-1\big) = 6-1 =5 >1
$$
it follows that all these factorizations are non--trivial.\\
\noindent Conversely, let $n=uv$ be a factorization of $n$.
Then $u,v\in\mathbb{S}_{2,3}$ because $\mathbb{S}_{2,3}$ is isolated.
Since $u,v\in\mathbb{S}_{2,3}$, we know from
\eqref{S=(6N-1)-cup-(6N+1)} that each of them is uniquely of the form $6t\pm1$
with $t\in\mathbb{N}^*$. So we have the following possibilities.\\
\noindent If $u\equiv v\equiv 1\pmod 6$, we write $v=6k_2+1$, $u=6k_1+1$ with $k_1\ge k_2$.
Then, defining
\begin{equation}\label{(k1,k2)-to-(k,a):(6k+1)(6(k-a)+1)}
k:=k_1,\qquad a:=k_1-k_2\in\{0,1,\dots,k-1\}
\end{equation}
we obtain $n=(6k+1)(6(k-a)+1)$.
This proves \eqref{u=v=1(mod-6)++}.

\noindent If $u\equiv v\equiv -1\pmod 6$, we write $v=6k_2-1$, $u=6k_1-1$ with $k_1\ge k_2$.
Then, defining
\begin{equation}\label{(k1,k2)-to-(k,a):(6k+1)(6(k-a)-1)}
k:=k_1,\qquad a:=k_1-k_2\in\{0,1,\dots,k-1\},
\end{equation}
we obtain $n=(6k-1)(6(k-a)-1)$.
This proves \eqref{u=v=-1(mod-6)--}.

\noindent If
$$
u\equiv +1\pmod 6 \iff u=6k_1+1 \hbox{ and }
v\equiv -1\pmod 6 \iff v=6k_2-1 \hbox{ with }
$$
both $k_1$ and $k_2$ are uniquely determined and we distinguish two cases.

\noindent If $k_1\ge k_2 ( \iff u\ge v)$ we set
\begin{equation}\label{(k1,k2)-to-(k,a):(6k+1)(6(k-a)-1)ge}
k:=k_1,\qquad a:=k_1-k_2\in\{0,1,\dots,k-1\}
\end{equation}
so that
$n=(6k+1)(6(k-a)-1)\in\{+-\}_{\ge}$.
This proves \eqref{u=1v=-1(mod-6)+-ge}.

\noindent If $k_1<k_2 ( \iff u < v)$ we set
\begin{equation}\label{(k1,k2)-to-(k,a):(6k+1)(6(k-a)-1)<}
k:=k_2,\qquad a:=k_2-k_1\in\{1,\dots,k-1\}
\end{equation}
so that
$n=     { (6k-1)(6(k-a)+1)} \in\{+-\}_{<}$.
This proves \eqref{u=1v=-1(mod-6)+-<} .
$\square$

\subsubsection{A priori estimates on the parameters $(k,a)$ introduced in Theorem \ref{the-(k,a)-param}}\label{sec:A-priori-est-on-(k,a)}

\begin{corollary}\label{cor:form-K(n)}\upshape
For a given $n\in \hbox{Comp}(\mathbb{S}_{2,3})$ and for any pair $(k,a)$ associated to $n$
as in
{\color{black}
Theorem \ref{the-(k,a)-param}
}
, one has with the notation \eqref{notat-[m,n]},
\begin{equation}\label{df-K(n)}
k\in K(n):=\begin{cases}
[\frac{\sqrt{n}-1}{6} , \frac{n-7}{42}] & \mbox{if } n\in \{++\} \\
[\frac{\sqrt{n}+1 }{6}, \frac{n+5}{30}] & \mbox{if } n\in \{--\} \\
[\frac{\sqrt{n+1}}{6},  \frac{n-5}{30}] & \mbox{if } n\in \{+-\}_{\ge} \\
[\frac{\sqrt{n+1}}{6}, \frac{n+7}{42}] & \mbox{if } n\in \{+-\}_{<}
  \end{cases}
\end{equation}
In particular, for each composite number $n\in \mathbb{S}_{2,3}$ with parameters $(k,a)$ in the
sense of Theorem {\ref{the-(k,a)-param}}, one has
\begin{equation}\label{max-interval-k}
\frac{\sqrt{n}-1}{6} \le k \le  \frac{n+5}{30}
\end{equation}
\end{corollary}
\ACproofstart \textbf{Proof}.
To prove \eqref{df-K(n)}, we have to prove the following inequalities:
\begin{equation}\label{lower-est-k}
k\ge
\begin{cases}
\frac{\sqrt{n}-1}{6} & \mbox{if } n\in \{++\} \\
\frac{\sqrt{n}+1 }{6}, & \mbox{if } n\in \{--\} \\
\frac{\sqrt{n+1}}{6}, & \mbox{if } n\in \{+-\}
\end{cases}
\end{equation}
\begin{equation}\label{upp-est-k}
k\le \begin{cases}
\frac{n-7}{42}, & \mbox{if } n\in \{+,+\} \\
\frac{n+5}{30}, & \mbox{if } n\in \{-,-\} \\
 \frac{n-5}{30}, & \mbox{if } n\in \{+,-\}_{\ge} \\
\frac{n+7}{42}, & \mbox{if }  n\in \{+,-\}_{<}
     \end{cases}
\end{equation}
Given $n\in \hbox{Comp}(\mathbb{S}_{2,3})\in\mathbb{N}^*$, we know from Theorem \ref{thm:(k,a)param-3class} that a pair $(k,a)$ is $n$-admissible in the following cases.\\
If $n\in \{++\} $, we know that
\begin{equation}\label{n-in-(++)}
n\overset{\eqref{case:(6k+1)(6(k-a)+1)b}}{=}
(6k+1)(6(k - a)+1)  \ ; \ a\in\{0,1,\dots,k-1\}
\end{equation}
Therefore, since $a\ge 0$,
$$
n=(6k+1)(6(k - a)+1)
\le (6k+1)(6k+1)
=(6k+1)^2
$$
$$
\iff \sqrt{n}\le 6k+1
\iff \frac{\sqrt{n}-1}{6}\le k
$$
which is the first inequality in \eqref{lower-est-k}.
\noindent If $n\in \{--\}$, we know that
$$
n=(6k-1)(6(k - a)-1)  \ , \ a\in\{0,1,\dots,k-1\}
$$
Since $a\ge 0$,
$$
n
=(6k-1)(6(k - a)-1)
\le (6k-1)(6k-1)
=(6k-1)^2
$$
$$
\iff \sqrt{n} \le 6k-1
\iff \frac{\sqrt{n}+1 }{6}\le k
$$
which is the second inequality in \eqref{lower-est-k}.\\
If $n\in \{+,-\}_{\ge}$,
$$
n\overset{\eqref{case:(6k+1)(6(k-a)-1)ge-b}}{=} (6k+1)(6(k-a)-1)  \ , \  a\in \{0,1,\dots, (k-1)\}
$$
then
$$
n=(6k+1)(6(k-a)-1) \le (6k+1)(6k-1) = 36k^2-1
$$
$$
\iff n+1 \le 36k^2
\iff \sqrt{n+1} \le 6k
\iff \frac{\sqrt{n+1}}{6} \le k
$$
which is the third inequality in \eqref{lower-est-k}.\\
If $n\in \{+,-\}_{<}$,
$$
n\overset{\eqref{case:(6k+1)(6(k-a)-1)<b}}{=} (6(k-a)+1)(6k-1)  \ , \  a\in \{1,\dots, (k-1)\}
$$
then
$$
n= (6(k-a)+1)(6k-1)
\le (6k+1)(6k-1)
= 36k^2-1
$$
$$
\iff \frac{\sqrt{n+1}}{6} \le k
$$
which is again the third inequality in \eqref{lower-est-k}.\\
\noindent The upper estimate on $k$.
If $n\in \{+,+\} $,
$$
n=(6k+1)(6(k - a)+1)
\overset{\eqref{n-in-(++)}}{\ge}  (6k+1)7 = 42k+7
\iff k\le \frac{n-7}{42}
$$
which is the first inequality in \eqref{upp-est-k}. If $n\in \{-,-\} $,
$$
n=(6k-1)(6(k - a)-1)  \ , \ a\in\{0,1,\dots,k-1\}
$$
Therefore
$$
n=(6k-1)(6(k - a)-1)
{\ge} (6k-1)5 = 30k - 5
\iff k \le \frac{n+5}{30}
$$
which is the second inequality in \eqref{upp-est-k}. If $n\in \{+,-\}_{\ge} $,
$$
n=(6k+1)(6(k-a)-1)
\ge (6k+1)5 = 30k + 5
\iff k\le \frac{n-5}{30}
$$
which is the third inequality in \eqref{upp-est-k}. If $n\in \{+,-\}_{<} $,
$$
n= (6(k-a)+1)(6k-1)
\ge 7(6k-1) = 42k - 7
\iff k\le \frac{n+7}{42}
$$
which is the fourth inequality in \eqref{upp-est-k}.
Since
$$
\frac{n-7}{42}\le \frac{n+5}{30},\qquad
\frac{n-5}{30}\le \frac{n+5}{30},\qquad
\frac{n+7}{42}\le \frac{n+5}{30},
$$
for $n>0$, the upper estimate in \eqref{max-interval-k} follows. The lower estimate in
\eqref{max-interval-k} follows immediately from \eqref{lower-est-k}.
$\qquad\square$

\begin{corollary}\label{cor:A-priori-est-on-a}\upshape
For $n$ and $(k,a)$ as in Corollary \ref{cor:form-K(n)}, $a$ satisfies the inequalities
\begin{equation}\label{upp-est-a}
a\le \begin{cases}
\frac{n-49}{42}, & \mbox{if } n\in \{+,+\} \\
\frac{n-25}{30}, & \mbox{if } n\in \{-,-\} \\
\frac{n-35}{30}, & \mbox{if } n\in \{+,-\}_{\ge} \\
\frac{n-35}{42}, & \mbox{if }  n\in \{+,-\}_{<}
     \end{cases}
\end{equation}
\textbf{uniformly in $ k\in\mathbb{N}^*$}. In particular, we have the unified estimate
\begin{equation}\label{unif-upp-est-a}
a\le \frac{n-25}{30} { < \frac{n}{30}}
\end{equation}
\end{corollary}
\ACproofstart \textbf{Proof}.
From Theorem \ref{thm:(k,a)param-3class}, we know that, for any $k\in\mathbb{N}^*$,
$a\le k-1$. Therefore the upper estimates \eqref{upp-est-k} on $k$ automatically give
the upper estimates \eqref{upp-est-a} on $a$ because
$$
a\le k-1 \le \begin{cases}
\frac{n-7}{42}-1 =\frac{n-49}{42}, & \mbox{if } n\in \{+,+\} \\
\frac{n+5}{30}-1=\frac{n-25}{30}, & \mbox{if } n\in \{-,-\} \\
\frac{n-5}{30}-1=\frac{n-35}{30}, & \mbox{if } n\in \{+,-\}_{\ge} \\
\frac{n+7}{42}-1=\frac{n-35}{42}, & \mbox{if }  n\in \{+,-\}_{<}
     \end{cases}
$$
Finally, \eqref{unif-upp-est-a} follows from
$$
\frac{n-49}{42} < \frac{n-35}{42} \quad;\quad
\frac{n-35}{30} <  \frac{n-25}{30}
$$
and,
$$
\frac{n-35}{42} < \frac{n-25}{30}
$$
$\qquad\square$
\begin{corollary}\label{cor:intervs-cand-sols}\upshape
For a given $n\in \beta \in\big\{ \{++\}, \{--\}, \{+-\}_{\ge}, \{+-\}_{<}\big\}$ and for
any pair $(k,a)$ associated to $n$ as in Theorem \ref{thm:(k,a)param-3class}, the parameter
$a$ must be
contained in the interval
\begin{equation}\label{C(+;p0)-aftr-prel-stp}
C_{++}:= [A_{++}, B_{++}] := [0,  ((n - 49)/42)]
\end{equation}
\begin{equation}\label{C(-;p0)-aftr-prel-stp}
C_{--}:= [A_{--}, B_{--}] := [0, ((n - 25)/30)]
\end{equation}
\begin{equation}\label{C(+-,ge;p0)-aftr-prel-stp}
C_{+-,\ge}:= [A_{+-,\ge} , B_{+-,\ge}] := [0 ,((n - 35)/30)]
\end{equation}
\begin{equation}\label{C+-,<;p0)-aftr-prel-stp}
C_{+-,<}:= [A_{+-,<} , B_{+-,< }] := [1, ((n - 35)/42)]
\end{equation}
In particular, any composite $n\in\mathbb{S}_{2,3}$ with parameters $(k,a)$, must satisfy
the condition
\begin{equation}\label{unif-int-all-beta}
a\in [0, ((n - 25)/30)]\subset [0, n/30]  =: [0, B]
\end{equation}
\end{corollary}
\noindent\textbf{Remark}.
For reasons that will be clear in Section \ref{sec:basic-estimate} below, we use the slightly worse upper bound
$B:= n/30$ rather than $(n - 25)/30$.

\ACproofstart \textbf{Proof}.
\eqref{C(+;p0)-aftr-prel-stp}, \eqref{C(-;p0)-aftr-prel-stp},  \eqref{C(+-,ge;p0)-aftr-prel-stp},
\eqref{C+-,<;p0)-aftr-prel-stp}, follow combining Theorem \ref{the-(k,a)-param} (lower estimate)
with Corollary \ref{cor:A-priori-est-on-a} (upper estimate).
Given them, \eqref{unif-int-all-beta} follows from \eqref{unif-upp-est-a} keeping into account
the fact that
\begin{equation}\label{unif-int-(++)(--)(-+<)}
C_{+-,<} \ \subset \ [1, ((n - 25)/30)]\subset [0, ((n - 25)/30)]
\end{equation}
$\qquad\square$

\noindent\textbf{Remark}.
Corollary \ref{cor:intervs-cand-sols} means that, \textbf{independently of the class
$\beta$}, condition \eqref{unif-int-all-beta} is a necessary condition for $a\in\mathbb{N}$ to
define a solution of one of the factorization problem for $n$.

\section{Quadratic equations associated to composite numbers }
\label{sec:Quadr-eqs-assoc-to-comp-nbrs}

\begin{theorem}\label{thm:the-(k,a)-param}\upshape
A number $n\in\mathbb{S}_{2,3}$ is composite iff there exists a pair
$$
(k,a)\in \mathbb{N}^*\times\mathbb{N}
$$
such that $n$ satisfies one of the following conditions.\\\\
(i) For $n\in\{++\}$:
\begin{equation}\label{k=f(a)-case-(++)}
\sqrt{9a^2 + n} = 6k - (3a - 1)
\quad,\quad a\in\{0,1,\dots,k-1\}
\end{equation}
(ii) For $n\in\{--\}$:
\begin{equation}\label{k=f(a)-case-(--)}
\sqrt{9a^2+n} = 6k - (3a + 1)
\quad,\quad a\in\{0,1,\dots,k-1\}
\end{equation}
(iii) For $n\in \{+-\}_{\ge}$:
\begin{equation}\label{k=f(a)-case-(+-)ge}
\sqrt{(3a+1)^2+n} = 6k - 3a
\quad,\quad a\in\{0,1,\dots,k-1\}
\end{equation}
(iv) For $n\in \{+-\}_{<}$:
\begin{equation}\label{k=f(a)-case-(-+)<}
\sqrt{(3a-1)^2+n} = 6k - 3a
\quad,\quad a\in\{1,\dots,k-1\}
\end{equation}
Moreover, if the pair $(k,a)$ solves any of these four equations, the number $k$ is uniquely determined by $a$.
\end{theorem}
\ACproofstart \textbf{Proof}.
From Theorem \ref{thm:3-clss-comp-numbs}, we know that a number $n\in \mathbb{S}_{2,3}$ is composite if and only if it belongs to one of the $3$ sets $\{++\}$, $\{--\}$, $\{+-\}=\{-+\} $ defined respectively
by \eqref{df-set-(++)},  \eqref{df-set-(--)}, \eqref{df-sets-(+-)=(-+)}.
From Theorem {\color{black}\ref{the-(k,a)-param}}, we know that
$$
n\in\{++\} \iff \exists  k\in\mathbb{N}^* \hbox{ and } a\in\{0,1,\dots,k-1\} \hbox{ such that }
$$
\begin{equation}\label{++a-eq}
(6k+1)(6(k - a)+1) - n = 0
\end{equation}
$$
n\in\{--\} \iff \exists  k\in\mathbb{N}^* \hbox{ and } a\in\{0,1,\dots,k-1\} \hbox{ such that }
$$
\begin{equation}\label{--a-eq}
(6k-1)(6(k - a)-1) - n = 0
\end{equation}
$$
n \in \{+,-\}_{\ge} \iff \exists\, k \in \mathbb{N}^*,\ a \in \{0,1,\dots,k-1\} \hbox{ such that }
$$
\begin{equation}\label{+-a-ge}
(6k+1)(6(k-a)-1) - n = 0
\end{equation}
$$
n \in \{+,-\}_{<} \iff \exists\, k \in \mathbb{N}^*,\ a \in \{1,\dots,k-1\} \hbox{ such that }
$$
\begin{equation}\label{+-a-<}
(6(k-a)+1)(6k-1) - n = 0
\end{equation}
Let us discuss these equations one by one.\\
$$
\eqref{++a-eq}\iff 0 = (6k+1)(6(k - a)+1) - n
= (6k+1)(6k - 6a+1) - n
$$
$$
= 36k^2 - 36ka+6k + 6k - 6a+1 - n
$$
$$
\iff 36k^2 - 36ka + 12k - 6a + 1 - n
= 36k^2 + (-3a + 1)12k - 6a + 1 - n
= 0
$$
$$
\iff k^2 + (-3a + 1)\frac{1}{3}k - \frac{1}{6}a + \frac{1 - n}{36}
= 0
$$
For fixed $a\in\{0,1,\dots,k-1\}$, this is a quadratic equation in $k$ equivalent to
$$
\left(k + (-3a + 1)\frac{1}{6}\right)^2 - (-3a + 1)^2\frac{1}{36}
- \frac{1}{6}a + \frac{1 - n}{36} = 0
$$
$$
\iff \left(k + (-3a + 1)\frac{1}{6}\right)^2
  = (-3a + 1)^2\frac{1}{36} + \frac{n - 1}{36} + \frac{1}{6}a
$$
$$
= (9a^2 + 1 - 6a)\frac{1}{36} + \frac{n - 1}{36} + \frac{1}{6}a
= \frac{9a^2 +n}{36}
$$
Since $9a^2 +n> 0$, this equation has always two real solutions given by
$$
k = -(-3a + 1)\frac{1}{6} \pm\sqrt{(-3a + 1)^2\frac{1}{36} + \frac{n - 1}{36} + \frac{1}{6}a}
$$
$$
= (3a - 1)\frac{1}{6} \pm\sqrt{\frac{9a^2}{36} + \frac{n}{36} }
= (3a - 1)\frac{1}{6} \pm\sqrt{\frac{9a^2+n}{36}}
= (3a - 1)\frac{1}{6} \pm\frac{1}{6}\sqrt{9a^2+n}
$$
and the only positive solution is
$$
k =  \frac{1}{6}\sqrt{9a^2+n}+\frac{3a - 1}{6}
\iff \sqrt{9a^2+n}= 6k - (3a - 1)
$$
which is \eqref{k=f(a)-case-(++)}. From \eqref{k=f(a)-case-(++)} it follows that, once $a$ is given,
$k\in \mathbb{N}^*$ is uniquely determined if it exists.

\noindent
$$
\eqref{--a-eq} \iff
0
= (6k-1)(6(k - a)-1) - n
= (6k-1)(6k - 6a-1) - n
$$
$$
= 36k^2 - 36ak - 6k -6k +6a +1 - n
= 36k^2 - 36ak - 12k +6a +1 - n
$$
$$
\iff 0 = 36k^2 - (3a + 1)12k +6a +1 - n
$$
$$
\iff 0 = k^2 - (3a + 1)\frac{1}{3}k +\frac{1}{6}a + \frac{1 - n}{36}
$$
$$
 = \left(k - (3a + 1)\frac{1}{6}\right)^2 -  \frac{(3a + 1)^2}{36} +\frac{1}{6}a + \frac{1 - n}{36}
$$
$$
\iff  \left(k - (3a + 1)\frac{1}{6}\right)^2
= \frac{(3a + 1)^2}{36} - \frac{a}{6} + \frac{n - 1}{36}
= \frac{9a^2 +1 +6a }{36} - \frac{6a}{36} + \frac{n - 1}{36}
$$
\begin{equation}\label{x}
\iff  \left(k - (3a + 1)\frac{1}{6}\right)^2
= \frac{9a^2+n}{36}
\end{equation}
Since $9a^2 +n> 0$, this equation has always two real solutions given by
$$
k = \frac{3a + 1}{6}\pm \sqrt{\frac{9a^2+n}{36}}
= \frac{3a + 1}{6}\pm \sqrt{\frac{9a^2+n}{36}}
$$
Now notice that
$$
\sqrt{\frac{9a^2+n}{36}} > \frac{3a + 1}{6}
\iff \frac{9a^2+n}{36} > \frac{(3a + 1)^2}{36} = \frac{9a^2 +1 +6a}{36}
$$
\begin{equation}\label{n-ge-6a+1}
\iff n > 6a+1
\end{equation}
But we know that $a\in\{0,1,\dots,k-1\}$ and
$$
n=(6k-1)(6(k - a)-1) = (6k-1)(6k-1 - 6a) \ge (6k-1)(6k-1 - 6(k-1))
$$
$$
=5(6k-1)=30k-5>6k-5\ge 6a+1
$$
So, \eqref{n-ge-6a+1} is satisfied for each $a\in\{0,1,\dots,k-1\}$.
Therefore, the only positive solution of equation \eqref{--a-eq} is
$$
k = \frac{3a + 1}{6} + \frac{1}{6}\sqrt{9a^2+n}
$$
which is equivalent to \eqref{k=f(a)-case-(--)}.
From \eqref{k=f(a)-case-(--)} it follows that, once $a$ is given,
$k$ is uniquely determined {\color{black} if it exists}.

\noindent
$$
\eqref{+-a-ge} \iff 0 = (6k+1)(6(k-a)-1) - n
= (6k+1)((6k-1)-6a) - n
$$
$$
= (36k^2-1) - (6k+1)6a - n
=36k^2 - 36ka - 6a - 1 - n
$$
$$
\iff 36(k^2 - ka) = 6a + 1 + n
\iff 36\left(\left(k-\frac{1}{2}a\right)^2 - \frac{1}{4}a^2\right) = 6a + n + 1
$$
$$
\iff 36\left(k-\frac{1}{2}a\right)^2 = 9a^2 + 6a + n + 1 = (3a + 1)^2 + n
$$
$$
\iff 6\left(k-\frac{1}{2}a\right) = \pm \sqrt{(3a + 1)^2 + n}
$$
$$
\iff 6k
= 3a \pm \sqrt{(3a + 1)^2 + n}
$$
and since $\sqrt{(3a + 1)^2 + n}>3a$, the solution with the minus sign is negative; hence the
only positive solution is
$$
6k = 3a + \sqrt{(3a + 1)^2 + n}
$$
which is equivalent to \eqref{k=f(a)-case-(+-)ge}.
From \eqref{k=f(a)-case-(+-)ge} it follows that, once $a$ is given, $k$ is uniquely determined
{\color{black} if it exists}.

\noindent Finally, the case \eqref{+-a-<} leads to
$$
0=\bigl(6(k-a)+1\bigr)\bigl(6k-1\bigr)-n
= 36k^2 - 36ka + 6a -1 - n
$$
$$
\iff 36(k^2 - ka) = n+1-6a
$$
$$
\iff 36\left(\left(k-\frac{1}{2}a\right)^2 - \frac{1}{4}a^2\right) = -6a + 1 + n
$$
$$
\iff 36\left(k-\frac{1}{2}a\right)^2 = 9a^2 -6a + 1 + n = (3a-1)^2 +n
$$
$$
\iff 6k = 3a \pm\sqrt{(3a-1)^2 +n}
$$
and, with arguments similar to those used in the proof of \eqref{k=f(a)-case-(+-)ge}, one deduces
\eqref{k=f(a)-case-(-+)<}. Similarly to the other cases, \eqref{k=f(a)-case-(-+)<} implies that,
once $a$ is given, $k$ is uniquely determined {\color{black} if it exists}.
$\square$

\subsection{Non--trivial factorizations implied by the quadratic equations}
\label{sec:Facts-impl-by-quadr-eqs}

Corollary \ref{cor:poss-decomp-n} below derives from Theorem \ref{thm:the-(k,a)-param} a
simpler characterization of the composite numbers $n\in\mathbb{S}_{2,3}$.
The conditions stated therein are central to the factorization algorithm of
Section \ref{sec:fact-alg-prelim-steps}.
\begin{corollary}\label{cor:poss-decomp-n}\upshape
A number $n\in\mathbb{S}_{2,3}$ is composite iff there exists
\begin{equation}\label{unif-int-all-beta-2}
a\in [0, (n/30)]  \overset{\eqref{unif-int-all-beta}}{=} [0, B]
\end{equation}
such that, for at least one of the equations \eqref{k=f(a)-case-(++)},
\eqref{k=f(a)-case-(--)},  \eqref{k=f(a)-case-(+-)ge},  \eqref{k=f(a)-case-(-+)<},
the square root appearing on the left hand side is a natural integer $b$. \\
In this case $n$ admits the following, class dependent, factorization.
\begin{equation}\label{n=(b+3a)(b-3a)}
n\in (\{++\}\cup \{--\}) \ \Rightarrow \ n = (b+3a)(b-3a)
\end{equation}
\begin{equation}\label{k=f(a)-case-(+-)ge2}
n\in \{+-\}_{\ge} \ \Rightarrow \ n = (b + (3a+1))(b - (3a+1))
\end{equation}
\begin{equation}\label{k=f(a)-case-(-+)<2}
n\in \{+-\}_{<} \ \Rightarrow \ n = (b + (3a-1))(b - (3a-1))
\end{equation}
By letting $a$ vary over all the values in $[0,B]$ satisfying the above conditions
in the relevant classes, \textbf{all non--trivial factorizations of $n$ are obtained}.
This fact will be restated in Corollary \ref{n-in-beta-comp-iff-Delta(beta)(a)-sqr}.
\end{corollary}
\ACproofstart \textbf{Proof}.
The last statement of Theorem \ref{thm:the-(k,a)-param} reduces the problem of deciding if
a number $n\in\mathbb{S}_{2,3}$ is composite to the problem of finding a natural integer
$a$ such that, for at least one of the equations \eqref{k=f(a)-case-(++)},
\eqref{k=f(a)-case-(--)},  \eqref{k=f(a)-case-(+-)ge},  \eqref{k=f(a)-case-(-+)<},
the square root appearing on the left hand side is a natural integer.
In this case there is a unique $k_{a}\in\mathbb{N}$ such that the pair $(k_{a},a)$
is a parametrization of $n$ in the sense of Theorem \ref{the-(k,a)-param}.
Furthermore, from Corollary \ref{cor:intervs-cand-sols}, we know that the parameter $a$
of any composite $n\in\mathbb{S}_{2,3}$ must satisfy condition \eqref{unif-int-all-beta}
which is \eqref{unif-int-all-beta-2}. Let $n\in\mathbb{S}_{2,3}$, $a\in [0, ((n - 25)/30)]$
and $b\in\mathbb{N}$ satisfy the condition of the theorem.\\
(i) If $n\in\{++\}$, condition \eqref{k=f(a)-case-(++)} implies that
$$
\sqrt{9a^2 + n} = b
\iff 9a^2 + n = b^2
\iff n = b^2 - 9a^2 = (b+3a)(b-3a)
$$
which is the part of \eqref{n=(b+3a)(b-3a)} concerning $\{++\}$.

\noindent (ii) If  $n\in\{--\}$, the fact that the square root on the left hand side of
condition \eqref{k=f(a)-case-(--)} shows that, also in this case, the factorization of $n$
is given by the part of \eqref{n=(b+3a)(b-3a)} concerning $\{--\}$.\\

\noindent (iii) If $n\in \{+-\}_{\ge}$, condition \eqref{k=f(a)-case-(+-)ge} implies that
$$
\sqrt{(3a+1)^2+n} = b
\iff (3a+1)^2+n = b^2
$$
$$
\iff n = b^2 - (3a+1)^2 = (b + (3a+1))(b - (3a+1))
$$
which is \eqref{k=f(a)-case-(+-)ge2}.

\noindent (iv) If $n\in \{+-\}_{<}$, condition \eqref{k=f(a)-case-(-+)<} implies that
$$
\begin{aligned}
\sqrt{(3a-1)^2+n} &= b
\iff (3a-1)^2+n = b^2\\
&\iff n = b^2 - (3a-1)^2 = (b + (3a-1))(b - (3a-1))
\end{aligned}
$$
which is \eqref{k=f(a)-case-(-+)<2}.
$\qquad\square$

\subsubsection{The functions $\Delta_{\beta}$ associated to the classes $S_{+}$ and $S_{-}$}
\label{sec:The-fcts-Delta(beta)}

The proof of Corollary \ref{cor:poss-decomp-n} of Section \ref{sec:Facts-impl-by-quadr-eqs}
and Corollary \ref{cor:intervs-cand-sols} of Section \ref{sec:A-priori-est-on-(k,a)} suggests
to associate to each of the three classes
\begin{equation}\label{the-3-classes}
S_{+} = \{++\}\cup \{-- \} \ , \ \{+-\}_{\ge}  \ , \   \{+-\}_{<}
\end{equation}
a quadratic function defined on the interval \eqref{df-init-set-of-cand-sol} in the following way.\\
\noindent The function associated with the class $S_{+}$ is
\begin{equation}\label{df-Delta(+)}
\Delta_{+}\colon a\in C_{0} = [0,B] := [0, ((n - 25)/30)]
\to \Delta_{+}(a) := n + 9a^2 \in\mathbb{N}
\end{equation}
The function associated with the class $\{+-\}_{\ge}$ is
\begin{equation}\label{df-Delta(-,ge)}
\Delta_{-,\ge}\colon a\in C_{0} = [0,B]
\to \Delta_{-,\ge}(a) := n + (3a + 1)^2 \in\mathbb{N}\\
\end{equation}
The function associated with the class $\{+-\}_{<}$ is
\begin{equation}\label{df-Delta(-,<)}
\Delta_{-,<}\colon a\in C_{0} = [0,B]
\to \Delta_{-,<}(a) := n + (3a - 1)^2\in \mathbb{N}
\end{equation}
\textbf{Remark}.
Note that $S_{+}$ is associated to a single function, while $S_{-}$ to two, one for each set of
the partition $S_{-}=\{+-\}_{\ge}  \cup   \{+-\}_{<} \ $.\\
\noindent In the following, to denote one of the
three functions \eqref{df-Delta(+)}, \eqref{df-Delta(-,ge)}, \eqref{df-Delta(-,<)}, we will
use the notations
\begin{equation}\label{notat-Delta(beta)-three-classes}
\Delta_{\beta} \quad , \quad
\beta\in\big\{ + \ , \ \{+-\}_{\ge}  \ , \   \{+-\}_{<}\big\}
\end{equation}
meaning that, by definition the functions $\Delta_{+} $, $\Delta_{\{+-\}_{\ge}} $,
$\Delta_{\{+-\}_{<}} $ are associated respectively to the classes $\{++\} \cup \{--\}$,
$\{+-\}_{\ge}$ and $\{+-\}_{<} \ $.\\
With these notations, the main conclusion of Corollary \ref{cor:poss-decomp-n} can be
rephrased as follows.
\begin{corollary}\label{n-in-beta-comp-iff-Delta(beta)(a)-sqr}\upshape
Let $\beta\in \left\{S_{+} {\color{black} \equiv +}  \, , \, \{+-\}_{\ge} \, , \, \{+-\}_{<}\right\}$.
A \textbf{necessary and sufficient condition for $n\in \beta$ to be composite} is that
there exists $a\in C_{0}$ such that, in the notation \eqref{df-Sqr(I)},
\begin{equation}\label{n-in-beta-comp-iff0}
a \in \Delta_{\beta}^{-1}(\operatorname{Sqr}(\mathbb{N}))
:=\Delta_{\beta}^{-1}(\hbox{Range}(\Delta_{\beta})\cap\hbox{Sqr}(\mathbb{N}))
\end{equation}
$$
:=\{a\in C_{0} \colon \Delta_{\beta}(a) \in \operatorname{Sqr}(\mathbb{N}) \}
$$
and if this is the case, an \textbf{explicit factorization of $n$} is deduced
as follows\\
$$
\Delta_{+}(a)= b^2 \overset{\eqref{df-Delta(+)}}{\iff} n + 9a^2 = b^2
\iff n= (b+3a)(b-3a)
$$
$$
\Delta_{-,\ge}(a)= b^2 \overset{\eqref{df-Delta(-,ge)}}{\iff}  n + (3a + 1)^2 = b^2
\iff n= (b+(3a+1))(b-(3a+1))
$$
$$
\Delta_{-,<}(a)= b^2 \overset{\eqref{df-Delta(-,<)}}{\iff} n + (3a - 1)^2= b^2
\iff n= (b+(3a-1))(b-(3a-1))
$$
{\color{black}
When $a$ varies in the set
$$
\bigcup_{\beta = + \, , \, \{+-\}_{\ge} \, , \, \{+-\}_{<}}
\Delta_{\beta}^{-1}(\hbox{Range}(\Delta_{\beta})\cap\hbox{Sqr}(\mathbb{N}))
$$
all factorizations of $n$ are obtained.
}
\end{corollary}
\ACproofstart \textbf{Proof}. As already mentioned, this is simply a re-phrasing of Corollary \ref{cor:poss-decomp-n} in the notations introduced in this section.
$\qquad\square$\\

\noindent The preceding discussion motivates the following definition.
\begin{definition}\label{df:cand-sol}\upshape
The interval
\begin{equation}\label{df-init-set-of-cand-sol}
[0, B] \overset{\eqref{unif-int-all-beta}}{=} [0, ((n - 25)/30)]
\end{equation}
is called the \textbf{initial set of candidate solutions of the factorization problem for $n$}
(simply \textbf{candidate solutions} in the following).
Moreover, any subset $C$ of the set $[0, B]$
will be called a set of
\textbf{candidate solution}.\\
\noindent A candidate solution $a\in C$ is called a \textbf{solution} iff
$\Delta_{\beta}(a)\in \hbox{Sqr}(\mathbb{N})$ (see Corollary \ref{n-in-beta-comp-iff-Delta(beta)(a)-sqr}).
\end{definition}

\subsection{Equivalence in $\mathbb{Z}_{p}$ of the square condition for $\hat{\Delta}_{+-,\ge;p}$
and $\hat{\Delta}_{+-,<;p}$}

{\color{black}
In the following we will use the following result (whose analogue in $\mathbb{N}$, not discussed
here for simplicity) is false.
}
\begin{lemma}\label{in-Zp-(+-,ge)(+-,<)equiv}\upshape
Let
$$
\epsilon_{\beta}=\begin{cases}
                   0, & \mbox{if } \beta=+ \\
                   +1, & \mbox{if } \beta=+-,\ge \\
                   -1, & \mbox{if } \beta=+-,<
                 \end{cases}
$$
The map
$$
f\colon r_{p}\in\mathbb{Z}_{p} \to f(r_{p}):= -r_{p}\in\mathbb{Z}_{p}
$$
exchanges the two equations in $\mathbb{Z}_{p}$ (in the unknown $r_{p}$)
\begin{equation}\label{eq-(+eps(beta)}
(3r_{p}+\epsilon_{\beta})_{p}^2 = b_{p}^2 - (n)_{p}
\quad,\quad \epsilon_{\beta} \in\{-1, +1\}
\end{equation}
In particular, for any $b_{p}^2\in\hbox{Sqr}(\mathbb{Z}_{p})$, $\bar{r_{p}}$ is a solution of
the equation
$$
\hat{\Delta}_{+-,\ge;p}(r_{p})=b_{p}^2
$$
$-\bar{r_{p}}$ is a solution of the equation
$$
\hat{\Delta}_{+-,<;p}(r_{p})=b_{p}^2
$$
\end{lemma}
\noindent\textbf{Remark}. Lemma \ref{in-Zp-(+-,ge)(+-,<)equiv} means that $r_{p}\in\mathbb{Z}_{p}$
is a $\{+-,\ge;p\}$-candidate solution iff $-r_{p}\in\mathbb{Z}_{p}$ is a $\{+-,<;p\}$-candidate
solution.
{\color{black}
In the algorithm, this result will be used to reduce the exhaustive checks of values
of the two functions $\hat{\Delta}_{+-,\ge;p}$ and $\hat{\Delta}_{+-,<;p}$ tothe values of
just one of them.
}\\
\ACproofstart \textbf{Proof}.
The functions $\hat{\Delta}_{\beta;p}$ have the form
$$
\hat{\Delta}_{\beta;p}(r_{p}) = (3r_{p}+\epsilon_{\beta})_{p}^2 + (n)_{p}
$$
Therefore
$$
\hat{\Delta}_{\beta;p}(r_{p})\in\hbox{Sqr}(\mathbb{Z}_{p})
\iff \exists b_{p}^2\in\hbox{Sqr}(\mathbb{Z}_{p})\colon
(3r_{p}+\epsilon_{\beta})_{p}^2 + (n)_{p}=b_{p}^2
$$
$$
\iff (3r_{p}+\epsilon_{\beta})_{p}^2 = b_{p}^2 - (n)_{p}
$$
{\color{black}But, an $r_{p}\in\mathbb{Z}_{p}$ satisfying \eqref{eq-(+eps(beta)} exists iff $-r_{p}$ satisfies
$$
(3(-r_{p})+\epsilon_{\beta})_{p}^2
=(-3r_{p}+\epsilon_{\beta})_{p}^2
=(3r_{p}-\epsilon_{\beta})_{p}^2
= b_{p}^2 - (n)_{p}
$$
}

$\square$

\section{A primality/factorization algorithm: preliminary steps}
\label{sec:fact-alg-prelim-steps}

\noindent The algorithm we are going to construct starts from:\\
(i1) a natural integer $n$;\\
(i2) the initial set $C_{0}=[0,B]$ of candidate solutions (see Definition \ref{df:cand-sol});\\
(i3) a family of primes $\mathcal{P}_{n;s}:=\{p_{j}\}_{j=1}^{s}$ ($s\in\mathbb{N}^*$)
selected according to the criteria described in Section \ref{sec:The-choice-of-auxil-primes} below
(and {\color{black}
, with more details,
}
in Section \ref{sec:stopping-prescr-algo});\\
(i4) the association of a necessary condition for $n$ to be composite, to each $p_{j}\in\mathcal{P}_{n;s}$. This condition is deduced from our characterization of composite
numbers in Corollary \ref{n-in-beta-comp-iff-Delta(beta)(a)-sqr} (see Lemma
\ref{lm:(p1,dots,pj)-necess-cond} below for its explicit form).

In the algorithm we distinguish three types of steps:\\
1) Some simple preliminary steps.\\
2) A sequence of iterated steps indexed by the primes $\{p_{j}\}_{j=1}^{s}$, starting
from $p_{1}$ and $C_{0}$ and
{\color{black}
depending on the parameter $\beta$ specifying the class to which $n$ belongs (see
}
\eqref{notat-Delta(beta)-three-classes} in Section \ref{sec:The-fcts-Delta(beta)}).
{\color{black}
The main property of this sequence is that the output of the $j$--th step ($j\ge 2)$
is obtained removing from the input at the same step all the candidate solutions that do not
satisfy the necessary condition associated to $p_{j}$ according to item (i4) above. In other words,
each step \textit{filters away} a certain number of candidates.\\
3) At the $s$-th step, the set of candidate solutions has been reduced to a set whose cardinality
is of order $\log(n)$ (see Section \ref{sec:stopping-prescr-algo}).\\
4) The last step of the algorithm consists in an exhaustive search on this set, i.e. we
verify the necessary and sufficient condition of Corollary
\ref{n-in-beta-comp-iff-Delta(beta)(a)-sqr}.
$n$ is prime iff no element in this set verifies this condition.
If some candidate solution verifies
}
this condition, Corollary
\ref{n-in-beta-comp-iff-Delta(beta)(a)-sqr} gives the corresponding factorization of $n$.\\
If we are only interested in one factorization, the algorithm stops here.
By continuing the exhaustive logarithmic search to completion, we generate all factorizations of $n$.

\noindent \textbf{Remark}.
Being based on necessary conditions, the algorithm \textbf{has an open structure}
in the sense that it can be improved, by introducing additional necessary conditions, without changing the basic structure of the algorithm.
{\color{black}
In our second paper {\color{blue}\cite{AcCapp2026a}} and our algorithms {\color{blue}\cite{AcCapp2026b,AcCapp2026c,AcCapp2026d,AcCapp2026e}} we produce several examples of how to exploit the open structure of our algorithm.
}

\subsection[ First preliminary steps of the algorithm: restrict $n$ to
$\mathbb{S}_{2,3}=\left(6\mathbb{N}^*+1\right) \cup \left(6\mathbb{N}^*-1\right)$ and determine
which of the two sets
{
of the partition of $\mathbb{S}_{2,3}$
 it belongs to.
}
]{ First preliminary steps of the algorithm: restrict $n$ to
$\mathbb{S}_{2,3}=\left(6\mathbb{N}^*+1\right) \cup \left(6\mathbb{N}^*-1\right)$ and determine
which of the two sets
{\color{black}
of the partition of $\mathbb{S}_{2,3}$
 it belongs to.
}
}\label{sec:Prel1-restr-to-S23}

\noindent The first preliminary step of the algorithm consists in calculating the remainder
of the division of $n$ by $6$.
From Proposition \ref{cor:capp.df-f} we know that, if the result is different from $\pm 1$,
then $n\notin\mathbb{S}_{2,3}$, i.e. it is divisible either by $3$ or by $2$.\\
In this case $n$ is composite and the algorithm stops
{\color{black}
 if we are only interested in one factorization of $n$.
 }\\

\noindent\textbf{If it doesn't stop}, knowing the remainder of the division and the fact that
the right hand side of the identity
$$
\mathbb{S}_{2,3}
\overset{\eqref{S=(6N-1)-cup-(6N+1)}}{=}
\left(6\mathbb{N}^*+1\right) \cup \left(6\mathbb{N}^*-1\right)
$$
is a partition of $\mathbb{S}_{2,3}$, we know which of the two alternatives holds
\begin{equation}\label{n-in-6(N* pm 1)}
\begin{cases}
n\in 6\mathbb{N}^*+1 ,& \mbox{or }  \\
n\in 6\mathbb{N}^*-1  &
\end{cases}
\end{equation}
From Theorem \ref{the-(k,a)-param} and the identities
\begin{equation}\label{Comp(mathbb(S23))=S+cupS-1}
\hbox{Comp}(\mathbb{S}_{2,3})
\overset{\eqref{Comp(mathbb(S23))=S+cupS-}}{=} S_{+}\cup S_{-}
\end{equation}
\begin{equation}\label{S+=(++)-cup-(--)}
S_{+} := \big\{n\in\hbox{Comp}(\mathbb{S}_{2,3}) \colon n \equiv 1\pmod 6\} = \{++\}\cup \{-- \}\big\}
\end{equation}
\begin{equation}\label{S+=(+-,ge)-cup-(+-,<)}
S_{-}:=\{n\in\hbox{Comp}(\mathbb{S}_{2,3}) \colon n\equiv -1\pmod 6\}=\{+-\}_{\ge}\cup\{+-\}_{<}\big\}
\end{equation}
we know that
\begin{equation}\label{know-which-Delta}
\begin{cases}
S_{+}=\{++\}\cup \{--\} \subset 6\mathbb{N}^*+1    \\
S_{-}=\{+-\}_{\ge} \, \cup \,   \{+-\}_{<} \subset 6\mathbb{N}^*-1  &
\end{cases}
\end{equation}
\noindent
This implies that, as already stated in the Remark after formula \eqref{df-Delta(-,<)}, to
determine whether $n$ is composite, the algorithm has to check only one quadratic function in
the class $ S_{+} $ but two in the class $ S_{-}$.\\
The reason why we cannot consider separately the two sets
 is due to the fact that, while it is simple to check if $n$ is in $S_{+}$ or in $S_{-}$,
the same is not true for the four sub-sets $\{+-\}_{\ge}$ and $\{+-\}_{<}$ is that such
a separation requires the knowledge of a non--trivial decomposition of $n$: but the
determination of the existence of such a decomposition is the goal of the algorithm.
\\
\noindent Corollary \ref{cor:intervs-cand-sols} shows that every admissible parameter $a$
associated with any of the possible classes in \eqref{know-which-Delta} satisfies \begin{equation}\label{Df-C0-b}
a\in C_{0}  := [0, (n/30)] =: [0,B]
\end{equation}
Therefore, after the first preliminary step, we only consider candidate solutions $a$ in
the interval $C_{0}$ defined above.

\section{The choice of the auxiliary primes}\label{sec:The-choice-of-auxil-primes}

We fix a finite strictly increasing sequence of primes, called \textbf{the auxiliary primes},
\begin{equation}\label{auxil-primes-incr-ord}
\mathcal{P}_{n;s} := \{ 5\le p_{1} < p_{2} < \cdots < p_{s} \}
\quad;\quad s\in\mathbb{N}^*
\end{equation}
satisfying the following requirements:
\begin{equation}\label{cond-ph-nmid-n}
p_{h} \nmid n \quad,\quad \forall h\in\{1,\dots, s\}
\end{equation}
\begin{equation}\label{cond-s-sim-log(n)}
s \sim  \log(n) \overset{\eqref{df-symb-f-sym-g}}{\iff} d_{1,s}\log(n) \le s \le d_{2,s}\log(n)
\quad,\quad d_{1,s} \, < \, d_{2,s}\in\mathbb{R}
\end{equation}
\begin{equation}\label{prod-ph>n}
P:=\prod_{h=1}^{s} p_{h} > { n/30    }
\end{equation}
\begin{equation}\label{cond-ps-le-dps-log(n)}
p_{s} \le d_{p_{s}}\log(n)
\end{equation}
\noindent Additional comments on the choice of the auxiliary primes,
can be found in Section \ref{sec:stopping-prescr-algo}.\\
\begin{lemma}\label{lm:auxiliary-primes}\upshape
The conditions \eqref{auxil-primes-incr-ord}, $\dots$, \eqref{cond-ps-le-dps-log(n)} are mutually
compatible. In particular, choosing
{
\begin{equation}\label{s>(log(n))/log(5/3)}
\frac{\log(n)}{\log(5/3)} < s < \frac{\log(n)}{\log(5/4)}
\end{equation}
}
and $d_{p_{s}}$ in \eqref{cond-ps-le-dps-log(n)} such that
\begin{equation}\label{cond-dps>log(5/3)/log(n)}
d_{p_{s}} > \frac{\log(5/3)}{\log(n)}
\end{equation}
{ then \eqref{prod-ph>n} is satisfied and \eqref{s>(log(n))/log(5/3)} is
compatible with \eqref{cond-ps-le-dps-log(n)} and \eqref{cond-s-sim-log(n)} with
$d_{1,s}:=1/\log(5/3) $ and $d_{2,s}=1/\log(5/4)$.
}
\end{lemma}
\ACproofstart \textbf{Proof}.
Condition \eqref{prod-ph>n} requires
$$
\prod_{h=1}^{s}p_{h} > n
\iff \sum_{h=1}^{s}\log p_{h}
 \ \overset{\eqref{auxil-primes-incr-ord}}{>} \ \log(n)
$$
and, since for each $h$, $p_{h}\ge 5> 5/3$, a sufficient condition for this is that the
first inequality in \eqref{s>(log(n))/log(5/3)} holds.
The second inequality is clearly compatible with the first.
The motivation of the constants $5/3$ and $5/4$ in the upper bound will be clarified in Section
\ref{sec:stopping-prescr-algo} below.
Condition \eqref{cond-ps-le-dps-log(n)} implies
$$
p_{h} \le d_{s}\log(n)  \ , \
\forall h\in\{1,\dots,s\} \quad,\quad d_{s}\in\mathbb{R}
$$
and therefore
$$
\prod_{h=1}^{s}p_{h} > n
\iff \sum_{h=1}^{s}\log p_{h}  > \log(n)
$$
If \eqref{cond-dps>log(5/3)/log(n)} holds, this condition is compatible
with \eqref{cond-ps-le-dps-log(n)}. In fact the compatibility condition is
$$
\sum_{h=1}^{s} d_{p_{s}}\log(n) =sd_{p_{s}}\log(n) > \sum_{h=1}^{s}\log p_{h}  > \log(n)
$$
$$
\Rightarrow sd_{p_{s}}\log(n) > \log(n)
\iff  sd_{p_{s}} > 1
$$
{
A sufficient condition for this is that
$$
\frac{\log(n)}{\log(5/3)}d_{p_{s}} > 1
\iff  \log(n) > \frac{\log(5/3)}{d_{p_{s}}}
\iff  d_{p_{s}} > \frac{\log(5/3)}{\log(n)}
$$
which is \eqref{cond-dps>log(5/3)/log(n)}.
}
$\qquad\square$

\noindent\textbf{Remark}.
In the following, we assume that $s$ and $d_{p_{s}}$ satisfy respectively \eqref{s>(log(n))/log(5/3)}
and \eqref{cond-dps>log(5/3)/log(n)}. { The possibility to choose $d_{p_{s}}$ very small
decreases the complexity of the algorithm.
}

\section{ Necessary conditions }\label{sec:necess-conds}

\subsection{ Some notations frequently used in the following}\label{sec:notations}

For $q\in\mathbb{N}^*$, we denote
\begin{equation}\label{introd-(a)q-notat}
(a)_{q} := a \pmod q
\end{equation}
and, for any set $I\subset \mathbb{N}$ and $q\in\mathbb{N}^*$,
\begin{equation}\label{df-(I)p0}
(I)_{q}
:=\{(a)_{q}\in \mathbb{Z}_{q}\equiv\{0,1,\dots,q-1\} \colon a\in I \}
\end{equation}
its residual set modulo $q$.
Recall that, for
$\beta\in \left\{S_{+} \equiv + \, , \, \{+-\}_{\ge} \, , \, \{+-\}_{<}\right\}$,
all the functions $\Delta_{\beta}$ described in Section \ref{sec:The-fcts-Delta(beta)}, are defined on the common domain \eqref{Df-C0-b}, i.e.
\begin{equation}\label{Df-C0-b-2}
C_{0}  \overset{\eqref{unif-int-all-beta}}{=} [0, n/30] =: [0,B]
\end{equation}

\subsection[ The
{
$p_{j}$-square conditions
}
]{ The
{\color{black}
$p_{j}$-square conditions
}
}\label{sec:p1-cdots-pj-square-conds}

In this section,
\begin{equation}\label{in-this-Sect-p-in-cal-P(n;s)-q-beta}
p\in\mathcal{P}_{n;s} \quad ; \quad q\in \mathbb{N}^*
\quad ; \quad \beta\in \left\{+  \, , \, \{+-\}_{\ge} \, , \, \{+-\}_{<}\right\}
\end{equation}
\begin{lemma}\label{lm:(p1,dots,pj)-necess-cond}\upshape
Denoting $\Delta_{\beta;q}$ the function defined by
\begin{equation}\label{df-Delta(beta;p)}
\Delta_{\beta;q}\colon a\in  C_{0}\to
\Delta_{\beta;q}(a)
:= (\Delta_{\beta}(a))_{q}\in \mathbb{Z}_{q}
\end{equation}
and
\begin{equation}\label{df-hat-Delta(beta;p)}
\hat{\Delta}_{\beta,q}  \colon r_{q}\in \mathbb{Z}_{q} \to (\Delta_{\beta}(r_{q}))_{q}
\in \mathbb{Z}_{q}
\end{equation}
the restriction of $\Delta_{\beta;q}$ to $\mathbb{Z}_{q}$, a necessary condition for an element
$a\in C_{0}$ to be a candidate solution is that
\begin{equation}\label{q-necess-cond}
(\Delta_{\beta}(a))_{q}
=\hat{\Delta}_{\beta,p}((a)_{q})  \in\operatorname{Sqr}(\mathbb{Z}_{q})
\quad,\quad\forall q\in \mathbb{N}^*
\end{equation}
In particular, for each $j\le s$, such an element must satisfy:
\begin{equation}\label{ph-necess-cond-j}
{\color{black}
\hat{\Delta}_{\beta;p_{j}}((a)_{p_{j}})\in \hbox{Sqr}(\mathbb{Z}_{p_{j}})
}
\end{equation}
\end{lemma}
\ACproofstart \textbf{Proof}.
The first identity in \eqref{q-necess-cond} follows from the fact that each
$\Delta_{\beta}$ is a quadratic polynomial and the map $a\mapsto (a)_{q}$ is a ring homomorphism.\\
This means that an $a\in  C_{0}$ satisfying the necessary condition\\
$(\Delta_{\beta}(a))_{q}\in\operatorname{Sqr}(\mathbb{Z}_{q})$ exists iff
$(a)_{p}\in (C_{1}(\mathcal{P}_{n;s}))_{p}$ has the same property.\\
According to the characterization of composite numbers in\\ Corollary \ref{n-in-beta-comp-iff-Delta(beta)(a)-sqr}, $n\in \beta$ is composite iff there exists an
$a\in [0, B]$ satisfying
\begin{equation}\label{n-comp-iff-Delta(a)-in-Sqr(N)}
\Delta_{\beta}(a) \in\operatorname{Sqr}(\mathbb{N})
\end{equation}
\eqref{n-comp-iff-Delta(a)-in-Sqr(N)} implies that, for any $q\in \mathbb{N}^*$, $a$ satisfies
\eqref{q-necess-cond} and this implies \eqref{ph-necess-cond-j}.
$\qquad\square$\\

\begin{definition}\label{df:C(beta;j)}\upshape
Let $C_{0}$ be as in \eqref{Df-C0-b-2} and $j\in\{1,\dots, s\}$.
An element $a\in C_{0}$ is said to satisfy the \textbf{$p_{j}$-square condition}
($j=1,\dots, s$) if it satisfies \eqref{ph-necess-cond-j}.
\end{definition}

\subsection{The first main estimate}\label{sec:first-main-estimate}

Our first main estimate follows from the fact that, according to the theory of quadratic residues,
the squares in a field $\mathbb{Z}_{p}$ ($p$ prime) are approximately half of the field's elements {\color{blue}\href{https://academic.oup.com/book/54489}{\NoHyper\cite[p.~87]{HardyWright2008}\endNoHyper}}.\\
\noindent We cannot directly apply this classical result because what we need to calculate is not
the number of quadratic residues, but of their inverse images under the functions
$\hat{\Delta}_{\beta;p_{h}}$, where we will use the notations:
\begin{equation}\label{def-beta}
\beta\in \left\{+  \, , \, \{+-\}_{\ge} \, , \, \{+-\}_{<}\right\}
\equiv \{-1,0,1\}
\quad;\quad p_{h}\in \mathcal{P}_{n;s}
\end{equation}
{\color{black}
where the symbol $\equiv$ means that we will use both set of indices for $\beta$
in different situations.
}\\
In fact from Lemma \ref{lm:(p1,dots,pj)-necess-cond}, we know that
a necessary condition for $a\in C_{0}$ to be a candidate solution, is that, for any
$h\in\{1,\dots, s\}$, it satisfies the necessary condition
\begin{equation}\label{ph-necess-cond-j|2}
\hat{\Delta}_{\beta;p_{h}}((a)_{p_{h}})\in \hbox{Sqr}(\mathbb{Z}_{p_{h}})
\end{equation}
which is equivalent to
\begin{equation}\label{ph-necess-cond}
a\in\hat{\Delta}_{\beta;p_{h}}^{-1}(\hbox{Sqr}(\mathbb{Z}_{p_{h}}))
:= \left\{a\in  \colon \hat{\Delta}_{\beta;p_{h}}((a)_{p_{h}})\in \hbox{Sqr}(\mathbb{Z}_{p_{h}})
\right\}
\end{equation}
\noindent The following theorem also {explains} why, in the algorithm, we choose $p\nmid n$.
\begin{definition}\label{df:equiv-factorizs}\upshape
Two factorization of $(n)_{p}$,
$$
(n)_{p} = xy \quad\hbox{and}\quad (n)_{p} = x'y'
$$
are called equivalent if, through the identity \eqref{x,y-equiv-b,c}, they define the
same pair $(b',c')$. In this case, we write $\{x,y\}\equiv \{x',y'\}$ and, if $\{x,y\}$
defines the pair $(b,c)$, we write $\{x,y\}\sim (b,c)$.
\end{definition}
\begin{theorem}\label{thm:card-Delta(+;p)(pm)(Sqr(Zp))}\upshape
If $p\ge5$ is a prime such that $p\nmid n$, then for any $C\subseteq C_{0}\subset_{fin} \mathbb{N}$ and for any
{$\beta\in\left\{+\,,\,\{+-\}_{\ge}\,,\,\{+-\}_{<}\right\}$}, one has
\begin{equation}\label{card-hat-Delta(beta;p)(pm)(Sqr(Zp))}
\left|(C)_{p}\cap\hat{\Delta}_{\beta;p}^{-1}\left(\hbox{Range}(\hat{\Delta}_{\beta;p})\cap
\hbox{Sqr}(\mathbb{Z}_{p})\right)\right|
\le \frac{p-1}{2}
\end{equation}
\end{theorem}
\ACproofstart \textbf{Proof}.
{
Since
$$
\left|(C)_{p}\cap\hat{\Delta}_{\beta;p}^{-1}\left(\hbox{Range}(\hat{\Delta}_{\beta;p})\cap
\hbox{Sqr}(\mathbb{Z}_{p})\right)\right|
\le \left|\hat{\Delta}_{\beta;p}^{-1}\left(
\hbox{Range}(\hat{\Delta}_{\beta;p})\cap
\hbox{Sqr}(\mathbb{Z}_{p})
\right)\right|
$$
we estimate the right hand side considering, as always possible, $\hat{\Delta}_{\beta;p}$
everywhere defined on $\mathbb{Z}_{p}$.
}
Recall that, for any $a\in C{\subseteq} C_{0}\subset_{fin} \mathbb{N}$ and any
\begin{equation}\label{beta-in-(1,0,1)}
\beta \in \{-1,0,1\}
\end{equation}
\begin{equation}\label{df-Delta(beta)nw-8}
\Delta_{\beta}(a) = (3a+\beta)^2 + n   \quad,\quad a\in C
\end{equation}
\begin{equation}\label{df-(Delta(beta))p-nw}
\hat{\Delta}_{\beta;p}(r)
= ((3r+\beta)^2 + n)_{p}
= ((3r+\beta)_{p})^2 + (n)_{p}
\quad, \ r\in { (C)_{p}\subseteq}  {\mathbb{Z}_{p}}
\end{equation}
{
Since the map $r\in\mathbb{Z}_{p} \mapsto (3r+\beta)_{p}$ is one-to-one for every beta,
$$
\hbox{Range}(\hat{\Delta}_{\beta;p})
= ((3\mathbb{Z}_{p}+\beta)_{p}^2 + n)_{p}
= (\mathbb{Z}_{p})^2 + n)_{p}
= (\hbox{Sqr}(\mathbb{Z}_{p}) + n)_{p}
$$
consequently
\begin{equation}\label{Sqr-cap-T(Sqr)}
\hbox{Range}(\hat{\Delta}_{\beta;p})\cap \hbox{Sqr}(\mathbb{Z}_{p})
= (\hbox{Sqr}(\mathbb{Z}_{p}) + n)_{p}\cap \hbox{Sqr}(\mathbb{Z}_{p})
\end{equation}
$$
= \{b^{2}\in \hbox{Sqr}(\mathbb{Z}_{p}) \colon \exists c^{2}\in \hbox{Sqr}(\mathbb{Z}_{p})
\hbox{ and } b^{2} = c^{2} + (n)_{p}\}
$$
$$
= \{b^{2}\in \hbox{Sqr}(\mathbb{Z}_{p}) \colon \exists c^{2}\in \hbox{Sqr}(\mathbb{Z}_{p})
\hbox{ and } (n)_{p} = b^{2} - c^{2} = (b + c)(b - c)\}
$$
all arithmetic operations being meant in $\mathbb{Z}_{p}$. Note that, if a
$c^{2}\in \hbox{Sqr}(\mathbb{Z}_{p})$ satisfying $(n)_{p} = b^{2} - c^{2}$ exists,
then it is uniquely determined because, under our assumptions, $(n)_{p}\ne 0$.
So, every element in $\hbox{Range}(\hat{\Delta}_{\beta;p})\cap \hbox{Sqr}(\mathbb{Z}_{p})$
defines a factorization of $(n)_{p}$. Moreover, since $(n)_{p}\ne 0$, in any of its factorizations
both factors must be different from zero.\\
Now notice that, in the identity
$$
b^{2} - c^{2} \overset{\eqref{Sqr-cap-T(Sqr)}}{=} (b + c)(b - c)
$$
the left hand side depends only on $b^{2}$ and $c^{2}$, while the right hand side depends on the
choice of their square roots, so we have four possibilities
\begin{eqnarray}
  b^{2} - c^{2}  &=& (b + c)(b - c) \label{(b,c)}\\
  b^{2} - c^{2}  &=& (-b + c)(-b - c) \phantomsection\label{(-b,c)}\\
  b^{2} - c^{2}  &=& (b - c)(b + c) \phantomsection\label{(b,-c)}\\
  b^{2} - c^{2}  &=& (-b - c)(-b + c) \phantomsection\label{(-b,-c)}
\end{eqnarray}
So, every element in $\hbox{Range}(\hat{\Delta}_{\beta;p})\cap \hbox{Sqr}(\mathbb{Z}_{p})$
defines a factorization of $(n)_{p}$ in $\mathbb{Z}_{p}^*$ (because $(n)_{p}\ne 0$), i.e. an unordered pair
$$
\{x,y\}\subset \mathbb{Z}_{p}^*
$$
satisfying
$$
(n)_{p} = xy \quad, \ x,y\in \mathbb{Z}_{p}^*
$$
Conversely, given a factorization of $(n)_{p}$ in $\mathbb{Z}_{p}^*$, since $2$ is invertible
in $\mathbb{Z}_p$, the system
$$
x = b'+c' \quad;\quad y = b'-c'
$$
has a unique solution given by
\begin{equation}\label{x,y-equiv-b,c}
\frac{x+y}{2} =: b' \quad;\quad \frac{x-y}{2} =: c'
\end{equation}
and $b'$ and $c'$ satisfy
\begin{equation}\label{x,y-equiv-b,c-identity}
(n)_{p} = xy = (b' + c')(b' - c') =  (b')^{2} - (c')^{2}
\iff (c')^{2}+(n)_{p} = (b')^{2}
\end{equation}
$$
\overset{\eqref{Sqr-cap-T(Sqr)}}{\iff} (b')^{2}\in
\hbox{Range}(\hat{\Delta}_{\beta;p})\cap \hbox{Sqr}(\mathbb{Z}_{p})
$$
where the last equivalence is due to the fact that, if $(b')^{2}$ exists, it uniquely
determines $(c')^{2}$.\\
The fact that the, formally different, four factorizations \eqref{(b,c)}, \eqref{(-b,c)},
\eqref{(b,-c)}, \eqref{(-b,-c)}, define the same factorization of $(n)_{p}$ suggests to
introduce the following equivalence relation.

\noindent In our case, if $\{x,y\}\sim (b,c)$, corresponding to the factorization
\eqref{(b,c)}, we have the following three additional possibilities.

1) Corresponding to \eqref{(-b,c)}, and omitting the common factor $1/2$,
$$
x+y = - x'-y' \quad \hbox{and} \quad x-y = x' - y'
$$
$$
\iff x+y + x'= -y' \quad \hbox{and} \quad x-y - x'= -y'
$$
Adding the two identities gives
$$
x+y + x' + x-y -x' = -2y'
\iff 2x = -2y'
\iff y' = -x
$$
and subtracting the second from the fist we get
$$
x+y + x' -x +y +x' = -y' +y'
\iff 2y + 2x' = 0
\iff x' = -y
$$
Therefore, in the case \eqref{(-b,c)}, we have
\begin{equation}\label{(-b,c)2}
\{x,y\}\equiv \{x',y'\} \ \iff \ \{x',y'\} = \{-y,-x\}
\end{equation}

2) Corresponding to \eqref{(b,-c)}, and omitting the common factor $1/2$,
$$
x+y = x'+y'  \quad \hbox{and} \quad x-y = -x'+y'
\iff x+y -x'= y'  \quad \hbox{and} \quad x-y +x'= y'
$$
Adding the two identities gives
$$
x+y -x' +x-y +x' = y' + y'
\iff  y' = x
$$
and subtracting the second from the fist we get
$$
x+y -x'  -x+y -x'= 0
\iff x'= y
$$
Therefore, in the case \eqref{(b,-c)}, we have
\begin{equation}\label{(b,-c)2}
\{x,y\}\equiv \{x',y'\} \ \iff \ \{x',y'\} = \{y,x\}
\end{equation}

3) Corresponding to \eqref{(-b,-c)}:
$$
\frac{x+y}{2} = - \frac{x'+y'}{2} \quad \hbox{and} \quad \frac{x-y}{2} = - \frac{x'- y'}{2}
$$
$$
\iff x+y+x' = -y'  \quad \hbox{and} \quad x-y + x' = y'
$$
Adding the two identities gives
$$
x+y+x' + x-y + x' = -y' + y'
\iff 2x+2x' = 0 \iff x' = -x
$$
and subtracting the second from the fist we get
$$
x+y+x' -x+y - x' = -2y'
\iff 2y = -2y' \iff y' = -y
$$
Therefore, in the case \eqref{(-b,-c)}, we have
\begin{equation}\label{(-b,-c)2}
\{x,y\}\equiv \{x',y'\} \ \iff \ \{x',y'\} = \{-x,-y\}
\end{equation}
Since we are dealing with unordered pairs, we see that the equivalence class of $\{x,y\}$
contains only the pair $\{-x,-y\}$ in addition to $\{x,y\}$.

\noindent Now notice that, since $\mathbb{Z}_{p}$ is a field, any factorization $\{x,y\}$
of $(n)_{p}$ is determined by a single parameter, because
$$
(n)_{p} = xy \iff y = x^{-1}(n)_{p}
\quad, \ x,y\in \mathbb{Z}_{p}^*
$$
i.e. all the pairs, corresponding to factorizations of $(n)_{p}$ have the form
\begin{equation}\label{struct-facts-np}
\{x,x^{-1}(n)_{p}\}
\quad, \ x\in \mathbb{Z}_{p}^*
\end{equation}
and the equivalence class of $\{x,x^{-1}(n)_{p}\}$ consists of $\{-x,-x^{-1}(n)_{p}\}$,
so that these classes are parametrized by the pairs $\{x,-x\}$ with $x\in\mathbb{Z}_{p}^*$.
Since $0=-0$, the number of these pairs $\{x,x^{-1}(n)_{p}\}$ equal to
\begin{equation}\label{count-pairs-x-minus-x}
\frac{p-2}{2} +1 = \frac{p-1}{2}
\end{equation}
\noindent However, for a given $n$, \textbf{not every pair of the form
\eqref{struct-facts-np} corresponds to a factorization} of $(n)_{p}$.\\
For example, the pair $\{x,x^{-1}(n)_{p}\}$ satisfies the condition
$$
x+x^{-1}(n)_{p} = 0
$$
corresponding to $b=0$, is equivalent to
$$
x^{-1}(n)_{p} = -x \ \iff \ -(n)_{p} = x^2
$$
i.e. to the fact that $-n$ is a square mod $p$, and it is known (see    {\color{blue}\href{https://academic.oup.com/book/54489}{\NoHyper\cite[pp.~83--84, 87]{HardyWright2008}\endNoHyper}}) that not all $n\ge 5$ enjoy this property.

\noindent Similarly, the pair  $\{x,x^{-1}(n)_{p}\}$ satisfies the condition
$$
x-x^{-1}(n)_{p} = 0
$$
corresponding to $c=0$, is equivalent to
$$
x^{-1}(n)_{p} = x \ \iff \ (n)_{p} = x^2
$$
i.e. to the fact that $n$ is a square mod $p$, and also this is not always true {\color{blue}\href{https://academic.oup.com/book/54489}{\NoHyper\cite[pp.~83--84, 87]{HardyWright2008}\endNoHyper}}.

\noindent It follows from \eqref{count-pairs-x-minus-x} that the total number of factorizations of $(n)_{p}$
is \textbf{at most} $(p-1)/2$.
$\qquad\square$
}

\section{Comb graph coordinates of $a\in\mathbb{N}^*$ based on $a$'s mixed radix decomposition}\label{sec:comb-graph-coordinates}
\noindent

\noindent The mixed radix representation used below is standard in computational number theory and residue arithmetic {\color{blue}\href{https://academic.oup.com/book/54489}{\NoHyper\cite[cf. pp.~58--60, 120--121, 144]{HardyWright2008}\endNoHyper}}. \\
Below, we give a proof of this representation in order to explain the notations and to make explicit some identities that will be frequently used in the following.
We use the convention that
\begin{equation}\label{convent-on-prod}
\prod_{\ell=1}^{0} ( \, \dots \, ) :=1
\end{equation}
and the dots in \eqref{convent-on-prod} mean that the equality holds whatever is
inside the parentheses.
\begin{theorem}\label{construct-CRT}\upshape
Let $a\in\mathbb{N}^*$ and let $(p_j)_{j\ge1}$ be a strictly increasing sequence of primes.
Then, for each $j\ge 1$, $a$ can be represented in the form\\
\begin{equation}\label{p1...pj-decomp-a}
a
= \sum_{h=1}^{j} (K_{p_{1},\dots,p_{h-1}})_{p_{h}} \left(\prod_{\ell=1}^{h-1} p_{\ell}\right)
 +  \left(\prod_{h=1}^{j} p_{h}\right)K_{p_{1},\dots,p_{j}}
\end{equation}
where the $K_{p_{1},\dots,p_{j}}\in\mathbb{N}$ are defined inductively by
the following properties
\begin{equation}\label{a<p1p2...pj}
K_{p_{1},\dots,p_{j}} := 0 \hbox{ if } a <  p_{1}\cdots p_{j}
\end{equation}
and, if
\begin{equation}\label{non-triv-cond-can-dec-a}
a \ge  p_{1}\cdots p_{j}
\end{equation}
\begin{equation}\label{Kp1p0:=a|Kp1p1:=kp1}
K_{p_{1},\dots,p_{0}} := a \quad;\quad K_{p_{1},p_{1}} := k_{p_{1}}
\quad;\quad
a = (a)_{p_{1}} + p_{1}k_{p_{1}}
\end{equation}
\begin{equation}\label{ph-decomp-k(p(h-1))}
K_{p_{1},\dots,p_{j-1}} = (K_{p_{1},\dots,p_{j-1}})_{p_{j}} + p_{j}K_{p_{1},\dots,p_{j}}
\quad, \quad \forall j\ge 2
\end{equation}
or equivalently for each $j\ge 2$,
\begin{equation}\label{notat-k(p(h-1))ph}
K_{p_{1},\dots,p_{j}}
=
\end{equation}
$$
= \ \begin{cases}
   0, & \mbox{if }
a \le \sum_{h=1}^{j} (K_{p_{1},\dots,p_{h-1}})_{p_{h}}\left(\prod_{\ell=1}^{h-1} p_{\ell}\right) \\
\frac{a - \sum_{h=1}^{j} (K_{p_{1},\dots,p_{h-1}})_{p_{h}}\left(\prod_{\ell=1}^{h-1} p_{\ell}\right)}
{\left(\prod_{h=1}^{j} p_{h}\right)}
, & \mbox{otherwise}
 \end{cases}
$$
Moreover, for each $j\in\mathbb{N}^*$,
\begin{equation}\label{reminder-in-Z(p_{1}...p_{j})}
\sum_{h=1}^{j} (K_{p_{1},\dots,p_{h-1}})_{p_{h}} \left(\prod_{\ell=1}^{h-1} p_{\ell}  \right)
\in \{0,1, \dots, \, p_{1}p_{2}\cdots p_{j}-1\}
\equiv\mathbb{Z}_{p_{1}p_{2}\cdots p_{j}}
\end{equation}
In particular, for each $j\in\mathbb{N}^*$, \eqref{p1...pj-decomp-a} is the (unique)
decomposition of $a$ $\mod (p_{1}\cdots p_{j})$ and this implies that\\
\begin{equation}\label{(a)-(p1...pj)}
(a)_{_{\left(\prod_{h=1}^{j} p_{h} \right)}}
= \sum_{h=1}^{j} (K_{p_{1},\dots,p_{h-1}})_{p_{h}} \left(\prod_{\ell=1}^{h-1} p_{\ell}  \right)
\end{equation}
\begin{equation}\label{(a)-pj}
(a)_{p_{j}} = \left(\sum_{h=1}^{j} (K_{p_{1},\dots,p_{h-1}})_{p_{h}}\left(\prod_{\ell=1}^{h-1}p_{\ell}\right)\right)_{p_{j}}
\end{equation}
\end{theorem}

\noindent\textbf{Remark}.
In the above theorem, $a$ is fixed, so we simply write
$K_{p_{1},\dots,p_{j}}$ (resp. $ k_{p_{1}}$) instead of  $K_{p_{1},\dots,p_{j}}(a)$ (resp.
$ k_{p_{1}}(a)$).
However in the following it will be often convenient to make this dependence explicit.
Moreover, the notation $K_{p_{1},\dots,p_{h-1}}$ instead of $r_{p_{1},\dots,p_{h-1}}$ (remainder)
is used to highlight the fact that, starting from $j=2$, the $p_{j}$--decomposition is not referred directly to the candidate solution $a$, but to the current fiber coordinate $K_{p_{1},\dots,p_{j-1}}$ produced by the preceding decompositions of $a$
(see \eqref{Kp1p0:=a|Kp1p1:=kp1}, \eqref{ph-decomp-k(p(h-1))} and Definition
\ref{def:(p1...pj)-comb-graph-coord-a} below).

\ACproofstart \textbf{Proof}.
One has,
\begin{equation}\label{p1-decomp-a}
a \overset{\eqref{Kp1p0:=a|Kp1p1:=kp1}}{=} (a)_{p_{1}} + p_{1}k_{p_{1}}(a)
\end{equation}
Using the notations \eqref{Kp1p0:=a|Kp1p1:=kp1}, \eqref{p1-decomp-a} can be written in the form
\begin{equation}\label{p1...pj-decomp-a-j=1}
a=\sum_{h=1}^{1} (K_{p_{1},\dots,p_{h-1}})_{p_{h}}  \left(\prod_{\ell=1}^{h-1} p_{\ell}  \right)
+  \left(\prod_{h=1}^{1} p_{h}\right)K_{p_{1},p_{1}}
\end{equation}
Using in it the $p_{2}$--decomposition of $k_{p_{1}}$
$$
k_{p_{1}}
= (k_{p_{1}})_{p_{2}} + p_{2}K_{p_{1},p_{2}}
= (k_{p_{1}})_{p_{2}} + p_{2}K_{p_{1},p_{2}}(k_{p_{1}})
$$
\eqref{p1-decomp-a} becomes
$$
a= (a)_{p_{1}} + p_{1}k_{p_{1}}
=(a)_{p_{1}} + p_{1}((k_{p_{1}})_{p_{2}} + p_{2}K_{p_{1},p_{2}})
$$
\begin{equation}\label{p1p2-dec-a}
=((a)_{p_{1}} + p_{1}(k_{p_{1}})_{p_{2}}) + p_{1}p_{2}K_{p_{1},p_{2}}
\end{equation}
Using the notations \eqref{Kp1p0:=a|Kp1p1:=kp1}, \eqref{ph-decomp-k(p(h-1))},
and \eqref{convent-on-prod}, \eqref{p1p2-dec-a} can be written as
\begin{equation}\label{p1...pj-decomp-a-j=2}
a
=\sum_{h=1}^{2}(K_{p_{1},\dots,p_{h-1}})_{p_{h}}  \left(\prod_{\ell=1}^{h-1} p_{\ell}  \right)
+  \left(\prod_{h=1}^{2} p_{h}\right)K_{p_{1},p_{2}}
\end{equation}
The first term in the right hand side of \eqref{p1p2-dec-a} satisfies
$$
(a)_{p_{1}} + p_{1}(k_{p_{1}})_{p_{2}}
\le (p_{1}-1) + p_{1}(p_{2}-1)
= p_{1}-1 - p_{1} + p_{1}p_{2}
=  p_{1}p_{2} - 1
$$
i.e., it belongs to $\mathbb{Z}_{p_{1}p_{2}}$. So, \eqref{p1p2-dec-a} is the $(p_{1}p_{2})$--decomposition of $a$.
The uniqueness of the $(p_{1}p_{2})$--decomposition then imply that \eqref{p1...pj-decomp-a-j=2} is \eqref{p1...pj-decomp-a} with $j=2$.\\
\noindent Suppose, by induction, that the identity \eqref{p1...pj-decomp-a} holds for some
$j\ge 2$.\\
Then, introducing the $p_{j+1}$--decomposition of $K_{p_{1},\dots, p_{j}}$,
$$
K_{p_{1},\dots, p_{j}}
= (K_{p_{1},\dots, p_{j}})_{p_{j+1}} + p_{j+1}K_{p_{1},\dots, p_{j},p_{j+1}}
$$
into the inductive form \eqref{p1...pj-decomp-a}, one obtains
\begin{equation}\label{struct-a-aft-pj-filt-t}
a = \sum_{h=1}^{j} (K_{p_{1},\dots,p_{h-1}})_{p_{h}} \left(\prod_{\ell=1}^{h-1} p_{\ell}\right)
+  \left(\prod_{h=1}^{j} p_{h}\right)K_{p_{1},\dots,p_{j}}
\end{equation}
$$
=\sum_{h=1}^{j} (K_{p_{1},\dots,p_{h-1}})_{p_{h}} \left(\prod_{\ell=1}^{h-1} p_{\ell}  \right)
 +  \left(\prod_{h=1}^{j} p_{h}\right) ((K_{p_{1},\dots, p_{j}})_{p_{j+1}} + p_{j+1}K_{p_{1},\dots, p_{j},p_{j+1}})
$$
$$
= \sum_{h=1}^{j} (K_{p_{1},\dots,p_{h-1}})_{p_{h}} \left(\prod_{\ell=1}^{h-1} p_{\ell}  \right)
+  (K_{p_{1},\dots, p_{j}})_{p_{j+1}} \left(\prod_{h=1}^{j} p_{h}\right)
+  \left(\prod_{h=1}^{j} p_{h}\right) p_{j+1}K_{p_{1},\dots, p_{j},p_{j+1}}
$$
$$
= \sum_{h=1}^{j+1} (K_{p_{1},\dots,p_{h-1}})_{p_{h}} \left(\prod_{\ell=1}^{h-1} p_{\ell}  \right)
+  \left(\prod_{h=1}^{j+1} p_{h}\right)K_{p_{1},\dots, p_{j},p_{j+1}}
$$
Therefore, by induction, \eqref{p1...pj-decomp-a} holds for each $j$. Moreover,
\eqref{p1...pj-decomp-a} with $j$ replaced by $j+1$ implies that
$$
\sum_{h=1}^{j+1} (K_{p_{1},\dots,p_{h-1}})_{p_{h}} \left(\prod_{\ell=1}^{h-1} p_{\ell}  \right)
=\sum_{h=1}^{j} (K_{p_{1},\dots,p_{h-1}})_{p_{h}} \left(\prod_{\ell=1}^{h-1} p_{\ell}  \right)
+  (K_{p_{1},\dots, p_{j}})_{p_{j+1}} \left(\prod_{h=1}^{j} p_{h}\right)
$$
$$
\le \left(\left(\prod_{h=1}^{j} p_{h}\right)-1\right)
+  (p_{j+1}-1) \left(\prod_{h=1}^{j} p_{h}\right)
$$
$$
= \left(\prod_{h=1}^{j} p_{h}\right)-1
+  p_{j+1}\left(\prod_{h=1}^{j} p_{h}\right)
- \left(\prod_{h=1}^{j} p_{h}\right)
= \left(\prod_{h=1}^{j+1} p_{h}\right)-1
$$
that is
$$
\sum_{h=1}^{j+1} (K_{p_{1},\dots,p_{h-1}})_{p_{h}} \left(\prod_{\ell=1}^{h-1} p_{\ell}  \right)
\in \mathbb{Z}_{p_{1}p_{2}\cdots p_{j+1}}
$$
Therefore, again by induction, \eqref{p1...pj-decomp-a} is the $(p_{1}\cdots p_{j})$--decomposition
of $a$ for each $j$.
It is clear that \eqref{p1...pj-decomp-a} implies \eqref{(a)-(p1...pj)} and \eqref{(a)-pj}.\\
The equivalence of \eqref{ph-decomp-k(p(h-1))} and
\eqref{notat-k(p(h-1))ph} is also proved by induction.
\noindent
\eqref{ph-decomp-k(p(h-1))} is the inductive definition of $K_{p_{1},\dots,p_{j}}$, so it holds
for all $j$, in particular for $j+1$. We have to prove that  $K_{p_{1},\dots,p_{j+1}}$ can be
equivalently written in the form \eqref{notat-k(p(h-1))ph} with $j$ replaced by $j+1$.\\
In the first part of the proof, we have already proved the case $j=2$ (see
\eqref{p1...pj-decomp-a-j=2}). Suppose it holds for some $j\ge 2$. Then
$$
K_{p_1,\ldots,p_{j+1}}
\overset{\eqref{ph-decomp-k(p(h-1))}}{=}
\frac{K_{p_1,\ldots,p_j}-(K_{p_1,\ldots,p_j})_{p_{j+1}}}{p_{j+1}}
$$
$$
\overset{\text{induction ass., }\eqref{notat-k(p(h-1))ph}}{=}
\frac{
 a-\displaystyle\sum_{h=1}^{j}(K_{p_1,\ldots,p_{h-1}})_{p_{h}}
 \left(\displaystyle\prod_{\ell=1}^{h-1}p_\ell\right)
 -(K_{p_1,\ldots,p_j})_{p_{j+1}}\left(\displaystyle\prod_{h=1}^{j}p_{h}\right)}
{\displaystyle\prod_{h=1}^{j+1}p_{h}}
$$
$$
=\frac{a-\displaystyle\sum_{h=1}^{j+1}(K_{p_1,\ldots,p_{h-1}})_{p_{h}}
\left(\displaystyle\prod_{\ell=1}^{h-1}p_\ell\right)}{\displaystyle\prod_{h=1}^{j+1}p_{h}}
$$
which is \eqref{notat-k(p(h-1))ph} for $j+1$.
By induction, the required equivalence follows.
$\qquad\square$

{\color{black}

\subsection{Geometric interpretation of the mixed radix decomposition in terms of comb graphs}
}

\noindent Definition \ref{def:(p1...pj)-comb-graph-coord-a} below interprets the coefficients
of $a$'s $p_{1}\cdots p_{j}$--decomposition \eqref{p1...pj-decomp-a} as \textbf{coordinates}
of the natural integer $a$ in the $p_{1}\cdots p_{j}$--basis. \\
This interpretation provides, for each given $q\in \mathbb{N}^*$, a geometric interpretation of
the natural integers $\mathbb{N}$ as a \textbf{comb graph} whose basis consists of
the elements of $\mathbb{Z}_{q}$ and, for each $r\in\mathbb{Z}_{q}$, the fiber at $r$ is the set
$$
r+q\mathbb{N} := \{r+qk \colon k\in\mathbb{N} \},\quad \hbox{which is in bijection with }\mathbb{N}
$$
The $q$--comb coordinates of number $a\in\mathbb{N}$ are given by the ordered pair $(r,k)$
uniquely determined by the $q$--decomposition of $a$ ($a=r+qk$) and conversely this equality, for
a given pair $(r,k)$, uniquely determines a number $a\in\mathbb{N}$. \\

\noindent The mixed--radix coordinates $r_{p_{h}}(a)$ introduced below determine
$(a)_{p_1\cdots p_j}$ through \eqref{(a)-(p1...pj)}; they are not, in general, the CRT coordinates $((a)_{p_1},\dots,(a)_{p_j})$, However, we will see that, in this case too, the geometric interpretation as a comb graph helps in gaining a good understanding of the algorithm's dynamics.\\
\begin{definition}\label{def:(p1...pj)-comb-graph-coord-a}\upshape
In the notations of Theorem \ref{construct-CRT}, for $a\in\mathbb{N}^*$, denoting
\begin{equation}\label{df-r(ph)(a)}
r_{p_{h}}(a):=  (K_{p_{1},\dots,p_{h-1}}(a))_{p_{h}}
\in \mathbb{Z}_{p_{h}} \ , \ h\in\{1,\dots, j\}
\end{equation}
the elements of the pair
\begin{equation}\label{df-(p1...pj)-comb-graph-coord-a}
\big((r_{p_{1}}(a),\dots,r_{p_{j}}(a)) \, , \, K_{p_{1},\dots,p_{j}}(a)\big)
\in\left(\prod_{l=1}^{j}\mathbb{Z}_{p_{l}}\right)\times\mathbb{N}
\end{equation}
are called the \textbf{$p_{1}\cdots p_{j}$--comb graph coordinates} of $a$. More explicitly:
\begin{equation}\label{df-(p1...pj)-comb-graph-coord-a-explicit}
\begin{cases}
(r_{p_{1}}(a),\dots,r_{p_{j}}(a))\in\prod_{l=1}^{j}\mathbb{Z}_{p_{l}},
& \mbox{ \textbf{basis coordinates} }  \\
K_{p_{1},\dots,p_{j}}(a)\in\mathbb{N}, & \mbox{ \textbf{fiber coordinate}}.
\end{cases}
\end{equation}
\end{definition}
\noindent\textbf{Remark}.
Notice for future use that, \textbf{given $a$ and} its $p_{1}\cdots p_{j}$--comb graph
\textbf{basis coordinates} $(r_{p_{1}}(a),\dots,r_{p_{j}}(a))$, its \textbf{fiber coordinate
is uniquely determined} by
\begin{equation}\label{K(p1...pj)-fcts-(a)(p1...pj)}
K_{p_{1},\dots,p_{j}}(a) \ \overset{\eqref{notat-k(p(h-1))ph}}{=} \
\frac{a-(a)_{p_{1}\cdots p_{j}}}{\left(\prod_{\ell=1}^{j} p_{\ell}\right)}
\end{equation}
This means that, for each $j\ge 1$, the $p_{1}\cdots p_{j+1}$--coordinates of $a$
\eqref{df-(p1...pj)-comb-graph-coord-a} ($(j+1)$ numbers) can be recovered the pair of numbers
\begin{equation}\label{df-(p1...pj)-comb-graph-coord-a2}
\big((a)_{p_{1}\cdots p_{j}} \, , \, K_{p_{1},\dots,p_{j}(a)}(a)\big)
\in\mathbb{Z}_{p_{1}\cdots p_{j}}\times \mathbb{Z}_{p_{j+1}}
\end{equation}
by means of the following simple operations. Since we know form \eqref{df-r(ph)(a)} that
$$
r_{p_{j+1}}(a):=(K_{p_{1},\dots,p_{j}}(a))_{p_{j+1}}
$$
\eqref{ph-decomp-k(p(h-1))} and \eqref{(a)-(p1...pj)} give respectively
$$
K_{p_{1},\dots,p_{j}}(a)
=r_{p_{j+1}}(a)+p_{j+1}K_{p_{1},\dots,p_{j+1}}(a)
$$
$$
(a)_{p_{1}\cdots p_{j+1}}
=(a)_{p_{1}\cdots p_{j}}
+\left(\prod_{h=1}^{j}p_{h}\right)r_{p_{j+1}}(a)
$$
Thus the information required for the transition from the $p_{1}\cdots p_{j}$--coordinates
of $a$ to its $p_{1}\cdots p_{j+1}$--coordinates is completely contained in the pair
$\big((a)_{p_{1}\cdots p_{j}},K_{p_{1},\dots,p_{j}}(a)\big)$.\\
This remark has been useful in the software implementation \cite{AcCapp2026b} of the algorithm.

\section[The second
{
main
}
estimate: exponential reduction of the set of candidate solutions by
necessary conditions ]{The second
{\color{black}
main
}
estimate: exponential reduction of the set of candidate solutions by
necessary conditions }\label{sec:basic-estimate}

\begin{theorem}\label{thm:basic-estimate}\upshape
Fix $j\le s$ and let $C\subset\mathbb{N}$ be a set satisfying the following conditions:\\
(i)
\begin{equation}\label{a-priori-bd-on-cand}
C\subset [0,B]= [0,(n/30)]
\end{equation}
(ii) In the notations of Definition \ref{def:(p1...pj)-comb-graph-coord-a} and the
Remark following it, the $p_{1} \cdots p_{j}$--comb decomposition of $C$ has the form
\begin{equation}\label{comb-grph-dec-of-C}
C=
\end{equation}
$$
\bigcup_{(r_{p_{1}},\dots,r_{p_{j}})\in\mathbb{Z}_{p_{1}}\times \cdots\times\mathbb{Z}_{p_{j}}}
\left\{a\in C \colon (a)_{p_{1}\cdots p_{j}} = \sum_{h=1}^{j} r_{p_{h}}
\left(\prod_{\ell=1}^{h-1} p_{\ell}\right) \ , \
\frac{a - (a)_{p_{1}\cdots p_{j}}}{\left(\prod_{h=1}^{j} p_{h}\right)} \in I_{r_{p_{1}}, \dots, r_{p_{j}}}\right\}
$$
where, for each
$(r_{p_{1}},\dots,r_{p_{j}})\in\mathbb{Z}_{p_{1}}\times \cdots\times\mathbb{Z}_{p_{j}}$,
\begin{equation}\label{elim-(k=0)-from-fibers}
I_{r_{p_{1}}, \dots, r_{p_{j}}}  :=
\bigg[1 \ , \ \frac{B - \sum_{h=1}^{j} r_{p_{h}}\left(\prod_{\ell=1}^{h-1} p_{\ell}\right)}
{\left(\prod_{h=1}^{j} p_{h}\right)}\bigg]
\end{equation}
with the usual convention that an interval $[A',B']$ is empty if $B'<A'$.

\noindent Then, for $1\le j\le s$, the cardinality of the { sequence of sets
in $\mathbb{N}$
\begin{equation}\label{df-S(beta;p1,p0)--S(beta;p1,p1)2}
C_{\beta;0}:=C_{0}
\end{equation}
\begin{equation}\label{(p1,dots,pj)-necess-cond2}
\hbox{and, for } j\ge 1, \ C_{\beta;j}:=
\end{equation}
$$
:=\bigg\{a\in C_{\beta;j-1} \colon \ \big((a)_{p_1},\dots,(a)_{p_j}\big)
\in\prod_{h=1}^{j}\hat{\Delta}_{\beta;p_{h}}^{-1}\!\left(\hbox{Sqr}(\mathbb{Z}_{p_{h}})\right)
\subseteq\prod_{h=1}^{j}\mathbb{Z}_{p_{h}}\bigg\}
$$
(see \eqref{ph-necess-cond-j})} satisfies the condition
\begin{equation}\label{basic-est}
|C_{\beta;j}|
\le 2^{-j}\prod_{h=1}^{j}\left(1+\frac{1}{p_{h}}\right)(n/30)
\le \left(\frac{3}{5}\right)^{j} (n/30)
\end{equation}
\end{theorem}
\ACproofstart \textbf{Proof}.
Notice that, since for each $j\le s$, $\prod_{l=1}^{j}\mathbb{Z}_{p_{l}}$ can be identified
with $\mathbb{Z}_{p_{1}\cdots p_{j}}$ via the Chinese remainder theorem,
condition
\begin{equation}\label{ph-necess-cond-j-prod-pj}
\hat{\Delta}_{\beta;p_{h}}((a)_{p_{h}})\in \hbox{Sqr}(\mathbb{Z}_{p_{h}})
\quad,\quad\forall h\in\{1,\dots, j\} \ , \ j\le s
\end{equation}
is equivalent to
\begin{equation}\label{(p1-cdots-pj)-necess-cond}
\hat{\Delta}_{\beta;p_{1}\cdots p_{j}}((a)_{p_{1}\cdots p_{j}}) :=
\end{equation}
$$
:= \begin{cases}
\hat{\Delta}_{\beta;p_{1}}((a)_{p_{1}})\in\hbox{Sqr}(\mathbb{Z}_{p_{1}}), & \mbox{if } j=1 \\
\hat{\Delta}_{\beta;p_{1}\cdots p_{j}}((a)_{p_{1}\cdots p_{j}})\in
\hbox{Sqr}(\mathbb{Z}_{p_{1}\cdots p_{j}}), & \forall j\in\{2,\dots, s\}
    \end{cases}
$$
For
\begin{equation}\label{a-in-(p1,dots,pj-1)}
a\in C
\end{equation}
denote
\begin{equation}\label{CRT-image-(a)(p1-cdots-pj)}
\Phi_{p_{1}\cdots p_{j}}(a)
:= \big((a)_{p_{1}},\dots,(a)_{p_{j}}\big)
\in \mathbb{Z}_{p_{1}}\times \cdots\times\mathbb{Z}_{p_{j}}
\end{equation}
the image of $(a)_{p_{1}\cdots p_{j}} \in (C)_{p_{1}\cdots p_{j}}\cap\mathbb{Z}_{p_{1}\cdots p_{j}}$
under the CRT isomorphism\\
{\color{blue}\href{https://academic.oup.com/book/54489}{\NoHyper\cite[pp.~120--121]{HardyWright2008}\endNoHyper}}
\begin{equation}\label{df-Phi}
a\in \mathbb{Z}_{p_{1}\cdots p_{j}}
\mapsto \Phi_{p_{1}\cdots p_{j}}(a) :=
\big((a)_{p_{1}},\dots,(a)_{p_{j}}\big)\in \prod_{h=1}^{j} \mathbb{Z}_{p_{h}}
\end{equation}

Since, for any $h\in\{1,\dots, j\}$
\begin{equation}\label{ph-necess-cond-for-(hat-Del(p1-cdots-pj-1)(a)}
(\hat{\Delta}_{\beta;p_{1}\cdots p_{j}}((a)_{p_{1}\cdots p_{j}}))_{p_{h}}
\overset{\eqref{df-hat-Delta(beta;p)}}{=}\hat{\Delta}_{\beta;p_{h}}((a)_{p_{h}})
\end{equation}
one has
$$
\hat{\Delta}_{\beta;p_{1}\cdots p_{j}}((a)_{p_{1}\cdots p_{j}})
\in \hbox{Sqr}(\mathbb{Z}_{p_{1}\cdots p_{j}})
 \ \overset{\Phi_{p_{1}\cdots p_{j}}}{\mapsto} \
$$
$$
\Phi_{p_{1}\cdots p_{j}}(\hat{\Delta}_{\beta;p_{1}\cdots p_{j}}((a)_{p_{1}\cdots p_{j}}))
:= \big(\hat{\Delta}_{\beta;p_{1}}((a)_{p_{1}}),\dots,\hat{\Delta}_{\beta;p_{j}}((a)_{p_{j}})
\big)\in \prod_{h=1}^{j} \hbox{Sqr}(\mathbb{Z}_{p_{h}})
$$
Therefore,
the necessary condition \eqref{q-necess-cond}, for an element $a\in C$ to be a
candidate solution, is that it belongs to the set $C_{\beta;j}$ defined by
\eqref{(p1,dots,pj)-necess-cond2}.
Expanding the set $C_{\beta;j}$ (see \eqref{(p1,dots,pj)-necess-cond2}) in comb
coordinates, one finds
$$
C_{\beta;j} =
$$
$$
\bigcup_{\substack{(r_{p_1},\dots,r_{p_j})\in\mathbb{Z}_{p_1}\times\cdots\times\mathbb{Z}_{p_j}\\
\left(\sum_{\nu=1}^{j}r_{p_\nu}(\prod_{\ell=1}^{\nu-1}p_\ell)\right)_{p_{h}}
\in\hat{\Delta}_{\beta;p_{h}}^{-1}\!
\left(\hbox{Sqr}(\mathbb{Z}_{p_{h}})\right)\subseteq\mathbb{Z}_{p_{h}},\ \forall h}}
\begin{cases}
\left\{a\in C:\ (a)_{p_1\cdots p_j}
=\sum_{h=1}^{j}r_{p_{h}}\left(\prod_{\ell=1}^{h-1}p_\ell\right) \right.\\
\mbox{ and }
\left.\frac{a-(a)_{p_1\cdots p_j}}{\prod_{h=1}^{j}p_{h}}\in I_{r_{p_1},\dots,r_{p_j}}\right\}
\end{cases}
$$
Since the union is disjoint, the cardinality of this set is
$$
|C_{\beta;j}|=
$$
$$
\sum_{\substack{(r_{p_1},\dots,r_{p_j})\in\mathbb{Z}_{p_1}\times\cdots\times\mathbb{Z}_{p_j}\\
\left(\sum_{\nu=1}^{j}r_{p_\nu}(\prod_{\ell=1}^{\nu-1}p_\ell)\right)_{p_{h}}
\in\hat{\Delta}_{\beta;p_{h}}^{-1}\!\left(\hbox{Sqr}(\mathbb{Z}_{p_{h}})\right)\subseteq\mathbb{Z}_{p_{h}},\ \forall h}}
\left|
\begin{cases}
\left\{a\in C:\ (a)_{p_1\cdots p_j}
=\sum_{h=1}^{j}r_{p_{h}}\left(\prod_{\ell=1}^{h-1}p_\ell\right) \right.\\
\mbox{ and }
\left.\frac{a-(a)_{p_1\cdots p_j}}{\prod_{h=1}^{j}p_{h}}\in I_{r_{p_1},\dots,r_{p_j}}\right\}
\end{cases}
\right|
$$
$$
\le\sum_{\substack{(r_{p_1},\dots,r_{p_j})\in\mathbb{Z}_{p_1}\times\cdots\times\mathbb{Z}_{p_j}\\
\left(\sum_{\nu=1}^{j}r_{p_\nu}(\prod_{\ell=1}^{\nu-1}p_\ell)\right)_{p_{h}}
\in\hat{\Delta}_{\beta;p_{h}}^{-1}\!\left(\hbox{Sqr}(\mathbb{Z}_{p_{h}})\right)\subseteq\mathbb{Z}_{p_{h}},\ \forall h}}
\left|\left\{a\in C\colon
\frac{a-(a)_{p_1\cdots p_j}}{\prod_{h=1}^{j}p_{h}}\in I_{r_{p_1},\dots,r_{p_j}}\right\}\right|
$$
$$
\le\sum_{\substack{(r_{p_1},\dots,r_{p_j})\in\mathbb{Z}_{p_1}\times\cdots\times\mathbb{Z}_{p_j}\\
\left(\sum_{\nu=1}^{j}r_{p_\nu}(\prod_{\ell=1}^{\nu-1}p_\ell)\right)_{p_{h}}
\in\hat{\Delta}_{\beta;p_{h}}^{-1}\!\left(\hbox{Sqr}(\mathbb{Z}_{p_{h}})\right)\subseteq\mathbb{Z}_{p_{h}},\ \forall h}}
\left|I_{r_{p_1},\dots,r_{p_j}}\right|
$$
From \eqref{elim-(k=0)-from-fibers} and \eqref{a-priori-bd-on-cand}, we see that
\begin{equation}\label{elim-(k=0)-from-fibers-t}
\left| I_{r_{p_{1}}, \dots, r_{p_{j}}}\right| :=
\left| \bigg[1 \ , \ \frac{B - \sum_{h=1}^{j} r_{p_{h}}\left(\prod_{\ell=1}^{h-1} p_{\ell}\right)}
{\left(\prod_{h=1}^{j} p_{h}\right)}\bigg]\right|
 \ \le \ \frac{B}{\prod_{h=1}^{j}p_{h}}
\end{equation}
Therefore
$$
|C_{\beta;j}|
\le \ \sum_{\substack{(r_{p_1},\dots,r_{p_j})\in\mathbb{Z}_{p_1}\times\cdots\times\mathbb{Z}_{p_j}\\
\left(\sum_{\nu=1}^{j}r_{p_\nu}(\prod_{\ell=1}^{\nu-1}p_\ell)\right)_{p_{h}}
\in\hat{\Delta}_{\beta;p_{h}}^{-1}\!\left(\hbox{Sqr}(\mathbb{Z}_{p_{h}})\right)\subseteq\mathbb{Z}_{p_{h}},\ \forall h}}
 \ \frac{B}{\prod_{h=1}^{j}p_{h}}=
$$
$$
\left|\left\{(r_{p_1},\dots,r_{p_j})\in\prod_{h=1}^{j}\mathbb{Z}_{p_{h}} \colon
\left(\sum_{\nu=1}^{j}r_{p_\nu}(\prod_{\ell=1}^{\nu-1}p_\ell)\right)_{p_{h}}
\in\hat{\Delta}_{\beta;p_{h}}^{-1}\!\left(\hbox{Sqr}(\mathbb{Z}_{p_{h}})\right)
\subseteq\mathbb{Z}_{p_{h}},\ \forall h\right\}\right| \
\frac{B}{\prod_{h=1}^{j}p_{h}}
$$
Now notice that the last statement of Theorem \ref{construct-CRT} implies that,
when $(r_{p_1},\dots,r_{p_j})$ varies in $\prod_{h=1}^{j}\mathbb{Z}_{p_{h}} $,
$(a)_{p_1\cdots p_j}=\sum_{h=1}^{j}r_{p_{h}}\left(\prod_{\ell=1}^{h-1}p_\ell\right)$ spans
bijectively the whole of $\mathbb{Z}_{p_1\cdots p_j}$. In particular, composing this mixed--radix bijection with the CRT isomorphism gives a bijection
$$
\Psi_j\colon (r_{p_1},\dots,r_{p_j})\in
\prod_{h=1}^{j}\mathbb{Z}_{p_{h}}
\longrightarrow
\left(\left(\sum_{\nu=1}^{j}r_{p_{\nu}}
\prod_{\ell=1}^{\nu-1}p_\ell\right)_{p_1},\dots,
\left(\sum_{\nu=1}^{j}r_{p_{\nu}}\prod_{\ell=1}^{\nu-1}p_\ell\right)_{p_j}\right)
\in\prod_{h=1}^{j}\mathbb{Z}_{p_{h}}
$$
Thus the following two sets are in bijective correspondence:
$$
\left\{(r_{p_1},\dots,r_{p_j})\in\prod_{h=1}^{j}\mathbb{Z}_{p_{h}} \colon
\left(\sum_{\nu=1}^{j}r_{p_\nu}(\prod_{\ell=1}^{\nu-1}p_\ell)\right)_{p_{h}}
\in\hat{\Delta}_{\beta;p_{h}}^{-1}\!\left(\hbox{Sqr}(\mathbb{Z}_{p_{h}})\right)
\subseteq\mathbb{Z}_{p_{h}},\ \forall h\right\}
$$
$$
\overset{\Psi_j}{\longleftrightarrow}
\left\{(s_{p_1},\dots,s_{p_j})\in\prod_{h=1}^{j}\mathbb{Z}_{p_{h}} \colon
s_{p_{h}}\in\hat{\Delta}_{\beta;p_{h}}^{-1}\!\left(\hbox{Sqr}(\mathbb{Z}_{p_{h}})\right)
\subseteq\mathbb{Z}_{p_{h}},\ \forall h\in\{1,\dots, j\}\right\}
$$
Therefore
$$
|C_{\beta;j}|
$$
$$
\le\left|\left\{(s_{p_1},\dots,s_{p_j})\in\prod_{h=1}^{j}\mathbb{Z}_{p_{h}} \colon
s_{p_{h}}\in\hat{\Delta}_{\beta;p_{h}}^{-1}\!\left(\hbox{Sqr}(\mathbb{Z}_{p_{h}})\right)
\subseteq\mathbb{Z}_{p_{h}},\ \forall h\right\}\right|
 \ \frac{B}{\prod_{h=1}^{j}p_{h}}
$$
$$
\overset{\eqref{card-hat-Delta(beta;p)(pm)(Sqr(Zp))}}{\le}\prod_{h=1}^{j}\frac{p_{h}+1}{2}\,\frac{B}{\prod_{h=1}^{j}p_{h}}
=2^{-j}\prod_{h=1}^{j}\left(1+\frac{1}{p_{h}}\right)B
$$
$$
\overset{\eqref{a-priori-bd-on-cand}}{\le}
2^{-j}\prod_{h=1}^{j}\left(1+\frac{1}{p_{h}}\right)(n/30)
\overset{p_{h}\ge 5}{\le}
2^{-j}\left(\frac{6}{5}\right)^{j} (n/30)
=\left(\frac{3}{5}\right)^{j} (n/30)
$$
which is \eqref{basic-est}.
$\qquad\square$ \\

\textbf{Remark}.
Notice that, in the proof of Theorem \ref{thm:basic-estimate}, we have used a slightly worse
estimate than the one proved in Theorem \ref{thm:card-Delta(+;p)(pm)(Sqr(Zp))}.
This is because just before making our paper public, we realized that our estimate in
Theorem \ref{thm:card-Delta(+;p)(pm)(Sqr(Zp))} could be improved (and surely it can be further
improved). However, the estimate of Theorem \ref{thm:basic-estimate} is sufficient to prove the exponential contraction of the cardinality of the comb graph representation of the
candidate solutions and many of the secondary estimates proved in the following depend on the estimate in Theorem \ref{thm:basic-estimate}. Therefore we have inserted the improved version
of \eqref{basic-est} in our second paper \cite{AcCapp2026a}.

\subsection{Stopping prescription for the algorithm}\label{sec:stopping-prescr-algo}

A first implication of \eqref{basic-est} is the following Lemma which shows that, if
{\color{black}
a set of candidate solutions
}
$C$
satisfies conditions (i) and (ii) of Theorem \ref{thm:basic-estimate}, then after a number of
steps logarithmic in $n$, the cardinality of the set of candidate solutions becomes itself
of logarithmic order in $n$ (stopping prescription) and therefore we can stop
the iterative steps of the algorithm and replace them by exhaustive search.
{
\begin{lemma}\label{lm:stopping-jc}\upshape
In the notations of Theorem \ref{thm:basic-estimate}, let $d_{2}>0$ be a real constant satisfying
\begin{equation}\label{n>30(d2)log(n)}
n>30d_2\log(n)
\end{equation}
Then the interval
\begin{equation}\label{stopping-interval}
\left[ \frac{\log(n)-\log\left(30d_{2}\log(n)\right)}{\log(5/3)} \, , \, s\right]
\end{equation}
is non-empty and, for any natural integer $j_{c} $ in this interval
\begin{equation}\label{log-est-|C(beta;jc)|}
|C_{\beta;j_{c}}|
\le 2^{-j_{c}}\prod_{h=1}^{j_{c}}\left(1+\frac{1}{p_{h}}\right)(n/30)
\le d_2\log(n)
\end{equation}
\end{lemma}
\ACproofstart \textbf{Proof}.
We know from \eqref{basic-est} that, for any $j_{c}\in\{1,\dots,s\}$,
\begin{equation}\label{basic-est-c}
2^{-j_{c}}\prod_{h=1}^{j_{c}}\left(1+\frac{1}{p_{h}}\right)(n/30)
\le \left(\frac{3}{5}\right)^{j_{c}} (n/30)
\end{equation}
Moreover, if $j_{c}\in\mathbb{N}$
\begin{equation}\label{lower-bd-jc-1-t}
\left(\frac{3}{5}\right)^{j_{c}} (n/30) \le d_2\log(n)
\iff j_{c}\log \frac{3}{5} + \log(n)  \le  \log 30d_2\log(n)
\end{equation}
$$
\iff \log(n) - \log 30d_2\log(n)   \le  j_{c}\log \frac{5}{3}
$$
$$
\iff j_{c}\ge
\frac{\log(n)-\log\left(30d_{2}\log(n)\right)}{\log(5/3)}
$$
So, every $j_{c}$ in the interval \eqref{stopping-interval} will be such that
\eqref{log-est-|C(beta;jc)|} is satisfied.
Recalling that
$$
s \ \overset{\eqref{s>(log(n))/log(5/3)}}{>} \  \frac{\log(n)}{\log(5/3)} >
\frac{\log(n)-\log\left(30d_{2}\log(n)\right)}{\log(5/3)} \overset{\eqref{n>30(d2)log(n)}}{>} 0
$$
we see that, with the choice of $s$ given by \eqref{s>(log(n))/log(5/3)}, the interval \eqref{stopping-interval} is non-empty, and therefore \eqref{log-est-|C(beta;jc)|} holds.
$\qquad\square$

\noindent\textbf{Remark}.
From the proof of Lemma \ref{lm:stopping-jc}, we see we see that the cardinality of the
interval \eqref{stopping-interval} is greater than
$\frac{\log\left(30d_{2}\log(n)\right)}{\log(5/2)}$.
}

\noindent\textbf{Remark}.
Since, for any $h=1,\dots,s$, $(1+ \left(\frac{-n}{p_{h}}\right))/2<1$, the map
$$
j\mapsto 2^{-j}\prod_{h=1}^{j}\left(1+\frac{1}{p_{h}}\right)
$$
is strictly decreasing. In particular, its minimum value is achieved in $j=s$.\\

\section{ The iterative steps of the algorithm}\label{sec:iterative-steps-algo}

\noindent Below, we describe the version of the algorithm that aims to find all factorizations
of the input number $n$.
If the goal is to find just one such decomposition, there is a non-zero probability that the algorithm will terminate before the final step.\\
Our algorithm works iteratively on the elements of $\mathbb{Z}_{p_{j}}$, in increasing order
of the $p_{j}$ starting from $j=1$. We often use the set-theoretical identification
$$
\mathbb{Z}_{q} \equiv \{0,1,\dots,q-1\} \quad,\quad q\in\mathbb{N}^*
$$
In this section, $j\in\{1,\dots,s\}$. \\
In our estimates of complexity, we only keep into account the number of square roots, in
$\mathbb{Z}_{p}$ (for some $p\sim \log(n)$) or in $\mathbb{N}$, not considering the
arithmetic operations.

\subsection{Input}\label{sec:Input}

Suppose that the input integer $n$ belongs to the class $S_{\beta}$ ($\beta=+,-$) and recall
that the initial interval of candidate solutions
\begin{equation}\label{df-C(P0)}
C_{P_{0}}:= \{a\in\mathbb{N} \colon 0\leq a\leq B\}
\equiv [0,n/30]
\quad;\quad B=\lfloor n/30\rfloor
\end{equation}
 is independent of the class $S_{\beta}$.

{
\subsection{General scheme of the iterative step}\label{sec:Gen-scheme-iterat-step}

Start from a set
$$
C \subset_{fin} \mathbb{N}^*
$$
with maximum element
\begin{equation}\label{df-BC}
B_{C} :=\max\{a\in C \}
\quad \hbox{(in the algorithm, $B_{C}\sim n $)}
\end{equation}
Given $q\in \mathbb{N}^*$, consider $C$ as a comb graph, i.e. a set bundle with projection map
$$
\pi_{q} \colon a\in C \to \pi_{q}(a) :=(a)\in_{q} (C)_{q} \subseteq \mathbb{Z}_{q}
$$
So, $(C)_{q}$ is the basis of the bundle and its fibers are
\begin{equation}\label{C-q-fibers}
\pi_{q}^{-1}(r) := \{a\in C \colon (a)_{q} = r \, \hbox{ and } (a)_{q}< a\}
\quad,\quad r\in (C)_{q}
\end{equation}
Note that \eqref{C-q-fibers} implies that a fiber does not contain its basis point.
So that we can use the identification
\begin{equation}\label{Cq-comb-coord}
C = (C)_{q} \, \cup \, \bigcup_{r\in (C)_{q}}\pi_{q}^{-1}(r)
\end{equation}
and all unions are disjoint. Moreover
$$
|(C)_{q}| \le q
$$
and, for any $r\in (C)_{q}$,
$$
|\pi_{q}^{-1}(r)| \overset{\eqref{C-q-fibers}}{=}
|\{a\in C \colon (a)_{q} = r \, \hbox{ and } (a)_{q}< a\}|
=|\{a\in C \colon a = r + hq \, \hbox{ and } r\ge 1\}|
$$
$$
=|\{r + hq\in C \colon r + hq\le B_{C} \, \hbox{ and } h\ge 1\}|
$$
$$
=|\{r + hq\in C \colon h\le \frac{B_{C}-r}{q}  \, \hbox{ and } h\ge 1\}|
$$
\begin{equation}\label{card-of-q-fiber}
=|\{r + hq\in C \colon h\in [1, \frac{B_{C}-r}{q}]\}|
\end{equation}
where all intervals are integer intervals.
Note that
$$
|\pi_{q}^{-1}(r)|
=|\{r + hq\in C \colon h\in [1, \frac{B_{C}-r}{q}]\}|
\le |[1, \frac{B_{C}-r}{q}]|
$$
\begin{equation}\label{upp-est-card-of-q-fiber}
= \left\lfloor\frac{B_{C}-r}{q}\right\rfloor \le \left\lfloor\frac{B_{C}}{q}\right\rfloor
\end{equation}
We enumerate the elements of $C$ in increasing order. Since in our case
$$
|C| \sim n \quad;\quad q < |C|
$$
we have
\begin{equation}\label{num-C}
C =\{c_{1}, \ldots, c_{\hat{q}}, \ldots, c_{q}, c_{q+1}, \ldots, c_{|C|} \}
\end{equation}
where
$$
\hat{q} := \max\{q\in\{1,\ldots,|C|\} \colon c_{q} < q \}
$$
and, if $ c_{\hat{q}} = c_{q}$, \eqref{num-C} is interpreted in the sense that
\begin{equation}\label{num-C-notat}
C =\{c_{1}, \ldots, c_{\hat{q}}, c_{q+1}, \ldots, c_{|C|} \}
\end{equation}
Notice that
$$
c_{\hat{q}} = c_{q} \iff \{c_{1}, \ldots, c_{\hat{q}} \} = \{0,1, \ldots, q-1 \} \subset C
$$

\noindent With these notations, the basis of the comb graph is the set
$$
(C)_{q} :=\{c_{1}, \ldots, c_{\hat{q}} \}
$$
and
$$
\bigcup_{r\in (C)_{q}}\pi_{q}^{-1}(r) = \{c_{\hat{q}+1}, \ldots, c_{q}, c_{q+1}, \ldots, c_{|C|} \}
$$

\subsubsection{Role of the single necessary condition}\label{sec:Role-single-nec-cond}

The crucial observation is that, in the algorithm, if an element $r$ of the basis $(C)_{q}$
does not satisfy the $\beta$-- necessary condition
\begin{equation}\label{beta-qnec-cond-on-r}
\hat{\Delta}_{\beta;q}(r)\notin\hbox{Sqr}(\mathbb{Z}_{q})
\end{equation}
is removed, then its whole fiber is removed for the reasons discussed in Section \ref{sec:p1-cdots-pj-square-conds}.
This removal is obtained by an exhaustively checking the condition \eqref{beta-qnec-cond-on-r}
on the set $(C)_{q}$ (of cardinality $\sim \log(n)$). \\
Thanks to the observation above, after this removal, the basis of the $q$-comb graph is reduced to
\begin{equation}\label{basis-C-beta-q-comb-coord}
B(C_{\beta;q})
:=\{r\in (C)_{q}\colon \hat{\Delta}_{\beta;q}(r)\in\hbox{Sqr}(\mathbb{Z}_{q})\}
\end{equation}
and the whole set $C$ is reduced to
\begin{equation}\label{C-beta-q-comb-coord}
C_{\beta;q}
 =  B(C_{\beta;q}) \, \cup \, \bigcup_{r\in B(C_{\beta;q})}\pi_{q}^{-1}(r)
\subset C
\end{equation}
Notice that the surviving fibers in $C_{\beta;q}$ are the same as they were in $C$: only their number decreases. The first main estimate of Section \ref{sec:first-main-estimate} implies that the cardinality of $B(C_{\beta;q})$
is
\begin{equation}\label{|B(C-beta-q)|sim(q/2)}
|B(C_{\beta;q})| \sim \frac{q}{2} \sim \log(n)
\end{equation}
Therefore, the cardinality of $ C_{\beta;q}$ is
$$
|C_{\beta;q}|
= \left|B(C_{\beta;q}) \, \cup \, \bigcup_{r\in B(C_{\beta;q})}\pi_{q}^{-1}(r)\right|
= |B(C_{\beta;q})| \, + \, \left|\bigcup_{r\in B(C_{\beta;q})}\pi_{q}^{-1}(r)\right|
$$
$$
= |B(C_{\beta;q})| \, + \, \sum_{r\in B(C_{\beta;q})}\left|\pi_{q}^{-1}(r)\right|
\overset{\eqref{upp-est-card-of-q-fiber}}{\le}
|B(C_{\beta;q})| \, + \, \sum_{r\in B(C_{\beta;q})}\left\lfloor\frac{B_{C}}{q}\right\rfloor
$$
\begin{equation}\label{est|(C)(beta;q)|}
= |B(C_{\beta;q})|\left(1 \, + \, \left\lfloor\frac{B_{C}}{q}\right\rfloor\right)
\sim \frac{q}{2}\left(1 \, + \, \left\lfloor\frac{B_{C}}{q}\right\rfloor\right)
\sim B_{C}\frac{1+\varepsilon_{q}}{2}
\end{equation}
where
$$
\varepsilon_{q} := \frac{q}{B_{C}} \sim \frac{\log(n)}{n}
$$
Applying to $C$ the same arguments used in the estimate \eqref{est|(C)(beta;q)|} and using
\eqref{Cq-comb-coord}, one obtains the estimate
$$
|C| \sim B_{C}(1+\varepsilon_{q})
$$
and comparing this result with \eqref{est|(C)(beta;q)|}, one sees that, in the transition from
$C$ to $C_{\beta;q}$, the cardinality of the set of candidate solutions approximately halves.\\
Theorem \ref{thm:basic-estimate} of Section \ref{sec:basic-estimate} gives a precise formulation of this intuitive argument.
}

\subsection{Step $p_{1}$}\label{sec:Step-p1}

Step $p_{1}$ consists of the following sub-steps.

\noindent \textbf{(1.1)}  Check if $p_{1}\mid n$. If it does, calculate the largest $n_{1}$ such
that $p_{1}^{n_{1}}\mid n$ and
keep in memory the pair $(p_{1}^{n_{1}}, n/p_{1}^{n_{1}})$ corresponding to the decomposition
$$
n = p_{1}^{n_{1}}\frac{n}{p_{1}^{n_{1}}}
$$
Since
$$
p_{1}^x \le n \iff x\log(p_{1}) \le \log(n)
$$
the calculation of $x$ requires a number of divisions
$$
x\le \frac{O(\log(n)}{\log(p_{1})}
$$
If $p_{1}\not| n$, go to the next sub-step.

\noindent \textbf{(1.2)} Apply the $p_{1}$ necessary condition.\\
For each element $r_{p_{1}}\in \mathbb{Z}_{p_{1}}$,
calculate $\widehat{\Delta}_{\beta;p_{1}}(r_{p_{1}})$.\\
\textbf{Remark}.
We always identify $\mathbb{Z}_{p_{1}}$ (as a set) with the set $\{0,1,\dots,p_{1}-1\}$.\\
Therefore, recalling that $p_{1}\sim\log(n)<n/30$, all the elements of $\mathbb{Z}_{p_{1}}$
are candidate solutions, i.e. elements of $C_{P_{0}}$.\\
\noindent \textbf{(1.3)} Calculating the square root in $\mathbb{Z}_{p_{1}}$ of each
$\widehat{\Delta}_{\beta;p_{1}}(r_{p_{1}})$ ($r_{p_{1}}\in\mathbb{Z}_{p_{1}}$), \\
construct the set
$$
C_{\beta;p_{1}}=
\widehat{\Delta}_{\beta;p_{1}}^{-1}
\left(\operatorname{Sqr}(\operatorname{Range}(\widehat{\Delta}_{\beta;p_{1}})\cap\mathbb{Z}_{p_{1}})\right)
\subset \mathbb{Z}_{p_{1}}\equiv\{0,1,\dots,p_{1}-1\}
$$
\begin{equation}\label{set-of-p1-sqrs}
=: \{c_{p_{1};1}, \dots, c_{p_{1};\hat{p}_{1}} \}
\end{equation}
of those $r_{p_{1}}$ such that $\widehat{\Delta}_{\beta;p_{1}}(r_{p_{1}})$ is a square
modulo $p_{1}$. We call this, the \textbf{output set of step $1$}
\\
\noindent \textbf{(1.4)}  Insert in memory the set \eqref{set-of-p1-sqrs}, whose cardinality is
of order $\log (n)$.

\subsection{The last step ($j=s+1$)}\label{sec:last-step}

We know, from the general estimate of Theorem \ref{thm:basic-estimate}, that the vertices of the whole output
comb graph, hence \textit{a fortiori} those of its basis, have cardinality of order $\log(n)$.
So, exhaustive search is possible. Since, in each step of the algorithm, we have not omitted
any candidate solution which satisfied the necessary conditions, because of Theorem \ref{thm:the-(k,a)-param}, Lemma \ref{lm:(p1,dots,pj)-necess-cond} and Corollary \ref{n-in-beta-comp-iff-Delta(beta)(a)-sqr}
we can conclude that the only surviving candidate solutions are in one-to-one correspondence
with the factorizations of $n$ in $\mathbb{N}$.

\end{document}